\documentclass[3p,sort&compress]{elsarticle}
\usepackage{amsmath,amssymb,amsfonts,mathptmx}
\usepackage{amsthm}
\usepackage{graphicx}
\usepackage{epstopdf}
\usepackage{placeins}
\usepackage{subfigure}
\usepackage{ulem}
\usepackage{xcolor}
\usepackage{bm}
\usepackage{url}
\usepackage[hidelinks,bookmarks=true,bookmarksnumbered=true]{hyperref}
\hypersetup{
  pdftitle={Global Dynamics of a Partially Degenerate Nonlocal Model for Cholera Transmission},
  pdfauthor={Yuwei Feng, Jinliang Wang},
  pdfsubject={Cholera epidemics; nonlocal dispersal; basic reproduction number; threshold dynamics},
  pdfkeywords={Cholera epidemics, Nonlocal dispersal, Basic reproduction number, Asymptotic behavior, Threshold dynamics}
}

\usepackage{thmtools}
\declaretheorem[name=Theorem,numberwithin=section]{theorem}
\declaretheorem[name=Lemma,sibling=theorem]{lemma}

\declaretheorem[name=Corollary,sibling=theorem]{corollary}

\declaretheorem[name=Remark,numberwithin=section]{remark}

\makeatletter
\renewenvironment{proof}[1][\proofname]{\par
  \pushQED{\qed}
  \normalfont\topsep6\p@\@plus6\p@\relax
  \trivlist
  \item[\hskip\labelsep\itshape#1\@addpunct{.}]\ignorespaces
}{
  \popQED\endtrivlist\@endpefalse
}
\makeatother

\numberwithin{equation}{section}

\begin{document}
\begin{frontmatter}


\title{Global Dynamics of a Partially Degenerate Nonlocal Model for Cholera Transmission}


\author{Yuwei Feng}

\address{Engineering Research Center of Agricultural Microbiology Technology, Ministry of Education \& Heilongjiang Provincial Key Laboratory of Ecological Restoration and Resource Utilization for Cold Region \& School of Life Sciences, Heilongjiang University, Harbin 150080, P. R. China}

\author{Ran Zhang,\ \ Jinliang Wang\corref{cor1}}

\cortext[cor1]{Corresponding author.}
\ead{jinliangwang@hlju.edu.cn}

\address{Heilongjiang Provincial Key Laboratory of the Theory and Computation of Complex Systems \& School of Mathematics and Statistics, Heilongjiang University, Harbin,
150080, China.}



\begin{abstract}
We investigate a spatially heterogeneous, partially degenerate cholera model with direct and waterborne transmission, where infected hosts disperse nonlocally while the pathogen remains stationary. We establish global well-posedness, asymptotic smoothness and the existence of a connected compact global attractor. Using the next-generation operator, we establish a sharp threshold governed by $\mathcal{R}_0$, determining the global stability of disease-free and endemic steady states. We further characterize the limiting behavior of $\mathcal{R}_0$ under extreme dispersal rates. Gaussian-kernel simulations show that local diffusion underestimates $\mathcal{R}_0$, endemic infection levels and persistence risk, highlighting the crucial role of host mobility in shaping cholera persistence and spatial spread.
\end{abstract}

\end{frontmatter}

\section{Introduction}\label{sec:intro}

Cholera is an acute diarrheal infection of humans caused by ingestion of water or food contaminated with the Gram-negative bacterium \textit{Vibrio cholerae}; the serogroups O1 and O139 are responsible for the disease in humans \cite{Ali2015,WHO2017,WHO2022}. Most infections are mild or even asymptomatic, yet asymptomatic and mildly infected individuals still shed the pathogen back into the environment and can infect others \cite{WHO2022}. In a minority of cases the disease takes a severe form: profuse watery diarrhoea leads to rapid dehydration, and death may follow within hours if the patient is left untreated, whereas timely and adequate rehydration is a simple and effective remedy \cite{Mari2012,WHO2022}. Cholera has caused several pandemics since the nineteenth century and remains endemic in many countries of Africa and South Asia, where it accounts for an estimated 1.3 to 4 million cases and 21000 to 143000 deaths every year \cite{Ali2015,WHO2017,WHO2022}.

Generally speaking, the two transmission routes of cholera epidemics interact with each other. The first is direct contact between individuals, and the second is indirect exposure to water contaminated by the pathogen that infected hosts shed \cite{David2006,Zindoga2011}. Both pathways are spatially heterogeneous, since the availability and quality of water, the level of sanitation and the density of hosts all vary from place to place; both are further modulated by human mobility, which carries the infection from one location to another and leaves the pathogen behind along the way \cite{Mari2012,Ali2015}. The infectious dose also depends on the pathogen itself: bacteria that have just been shed by a patient are far more infectious than those that have spent some time in the water, a phenomenon known as hyperinfectivity \cite{David2006}. Control measures accordingly combine safe water, sanitation and hygiene with rehydration therapy and, increasingly, with vaccination \cite{WHO2017,WHO2022}, and choosing where to allocate them is a question of space as much as of time. Human mobility and spatial heterogeneity are therefore central to the transmission of cholera, and models of the disease have to resolve both at the same time; in the modeling literature the two pathways above are usually encoded in systems of nonlinear differential equations, and reaction--diffusion models, with or without convection, provide the standard framework for the resulting questions \cite{Mari2012,WangJDDE2021,WangJDDE2023,WangJDE2024,CaiJFI2020,CaiAMM2020,LiIJB2025,FengWangWu,FengWang2024SAM}.

The above observations prompt us to provide spatially explicit descriptions of host movement and transmission. Throughout the paper, $\Omega \subset \mathbb{R}^n$ ($n \geq 1$) is a bounded domain with smooth boundary $\partial \Omega$ which is isolated from the outside for the host population, and $x$ and $t$ denote position in $\Omega$ and time, respectively. Our starting point is the degenerate reaction--diffusion cholera model of \cite{WangWu2022MCS}:
\begin{equation}\label{eq:cholera-local}
\left\{
\begin{aligned}
&\frac{\partial \bar{I}}{\partial t} = d_I \Delta \bar{I} + \alpha(x)(H(x) - \bar{I})\bar{I} + \beta(x)(H(x) - \bar{I})\bar{P} - b(x)\bar{I}, & x \in \Omega, & \quad t > 0, \\
&\frac{\partial \bar{P}}{\partial t} = c(x)\bar{I} - m(x)\bar{P}, & x \in \Omega, & \quad t > 0,\\
&\frac{\partial \bar{I}}{\partial \textbf{n}}  =0,  & x \in \partial \Omega, & \quad t > 0,\\
&\bar{I}(x, 0)=\bar{I}^{0}(x) \geq 0, \quad \bar{P}(x, 0)=\bar{P}^{0}(x) \geq 0, & x \in \bar{\Omega}.
\end{aligned}
\right.
\end{equation}
In system \eqref{eq:cholera-local} the unknowns $\bar{I}(x,t)$ and $\bar{P}(x,t)$ are the densities of infected hosts and of \textit{Vibrio cholerae} in the water source, respectively. Infected hosts disperse by Brownian motion at rate $d_I > 0$ and are removed at rate $b(x)$; the positive function $H(x)$ prescribes the total human population, which is assumed to remain at this level throughout the epidemic. Transmission follows the two pathways described above, with rates $\alpha(x)$ and $\beta(x)$, while the pathogen is shed by infected hosts at rate $c(x)$ and is lost at rate $m(x)$. The Neumann condition in \eqref{eq:cholera-local} expresses the isolation of $\Omega$: no host crosses the boundary $\partial \Omega$, whose outward unit normal is $\textbf{n}$. The initial data $\bar{I}^{0}$ and $\bar{P}^{0}$ are nonnegative and continuous. The basic reproduction number of \eqref{eq:cholera-local}, written $\mathcal{R}_0(d_I)$, is the spectral radius of the next generation operator (NGO) associated with the model in the sense of the general theory of \cite{Diekmann1990JMB,Thieme2009}; it is a sharp threshold of the disease, since the disease-free steady state (DFSS) is globally asymptotically stable when $\mathcal{R}_0<1$, whereas for \(\mathcal R_0>1\), the system admits a unique positive steady state, which is globally asymptotically stable. How this threshold depends on host mobility was also settled in that work: $\mathcal{R}_0(d_I)$ is monotonically decreasing in $d_I$, it approaches the maximum over $x\in\Omega$ of the local basic reproduction number as $d_I \to 0$, and it approaches the $b$-weighted spatial average of the same quantity as $d_I \to \infty$. Host mobility thus governs both the persistence of cholera and the way the infection is distributed in space, low mobility concentrating infections in the most favourable locations and high mobility spreading them out. When all coefficients of \eqref{eq:cholera-local} are constant, the unique positive equilibrium is globally attractive by a Lyapunov function \cite{WangWu2022MCS}.

The spatial cholera literature has incorporated a range of additional biological mechanisms. Distinct dispersal rates for susceptible and infected hosts were considered in \cite{WangJDDE2021}, while \cite{WangJDDE2023} combined such rates with bacterial hyperinfectivity. Other studies have included convection along water currents and different infectivities \cite{LiIJB2025}, nonlocal time delays in heterogeneous environments \cite{WangJDE2024},  and vaccination age \cite{CaiJFI2020}.
Despite these differences in biological detail, host movement in the reaction--diffusion models cited above is typically described by the Laplace operator, which corresponds to Brownian motion between immediately adjacent locations. Reaction--diffusion equations provide a classical framework for spatial population dynamics \cite{Murray2003}, and the Laplace operator is appropriate when movement remains local relative to the size of the habitat. Human movement often includes long-distance trips that local Brownian diffusion cannot represent directly. To address this limitation, a standard remedy is to replace the diffusion term $\Delta \bar{I}$ in \eqref{eq:cholera-local} by the nonlocal dispersal operator
\begin{equation}\label{eq:nonlocal-operator}
 \int_{\Omega} J(x - y) \bar{I}(y,t) \mathrm{d}y- \int_{\Omega} J(y-x) \bar{I}(x,t)\mathrm{d}y
\end{equation}
in which the symmetric probability density $J$ gives the relative frequency of jumps of a given length; the first integral collects the hosts that arrive at $x$ from other locations $y$, and the second removes the hosts that leave $x$. Symmetry of $J$ makes the two integrals compensate when they are integrated over $\Omega$, so that dispersal alone neither creates nor destroys hosts. We take $J$ Lipschitz on $\mathbb{R}^n$ and
\[
J(\cdot)\in C(\mathbb{R}^n),\ J(0)>0,\ J(x)=J(-x) > 0,\ \int_{\mathbb{R}^n} J(x)\mathrm{d}x=1.
\]
Operators of this kind have been used for SIR-type epidemics \cite{KuniyaWang2018NARWA}, for infection dynamics with delay \cite{Qiu2018}, for the evolution of dispersal \cite{Hutson2003JMB}, for birth-pulse populations \cite{WuZhao2019} and for epidemic spread on time-varying domains \cite{Lin2025}, and the principal spectral theory of nonlocal operators together with the asymptotics of the associated basic reproduction numbers has been developed in \cite{Zhang2024,Zhang2021,Zhang2022}.

Since we replaced the Laplace term with \eqref{eq:nonlocal-operator}, so the semiflow of a nonlocal model is typically neither compact nor asymptotically compact, and the classical theory of dissipative dynamical systems \cite{Hale1989,Zhao2017} cannot be applied as it stands. The degenerate structure of \eqref{eq:cholera-local} amplifies the difficulty: because the pathogen does not diffuse, its equation inherits compactness neither from a diffusion operator nor from its own dynamics, and the two components can only be handled jointly. Nonlocal epidemic models analyzed so far either disperse every compartment or, as in the recent model for mosquito-borne disease \cite{HanBaiLou2025}, combine nonlocal host movement with a vector compartment rather than a waterborne pathogen, whereas degenerate cholera models such as \cite{WangWu2022MCS} keep host movement local. To our knowledge, for cholera, a stationary pathogen pool and hosts that move over long distances have therefore not yet been studied within a single model.
Accordingly, we ask whether the threshold theory extends to nonlocal host movement, how $\mathcal R_0$ behaves at low and high dispersal rates, and whether local diffusion underestimates or overestimates $\mathcal R_0$ and the endemic infection level relative to the nonlocal model.

We address them for a nonlocal version of \eqref{eq:cholera-local} that rests on two modeling assumptions. \begin{itemize}
\item \emph{The total human population is fixed.} Following \cite{WangWu2022MCS}, the number of humans is prescribed by $H(x)$ and is not modified by the epidemic.
\item \emph{Only infected hosts undergo nonlocal dispersal.} The pathogen remains immobile in the water environment \cite{WangWu2022MCS,LiIJB2025}. Infected hosts jump from a location $y$ to a location $x$ with probability density $J(x-y)$ instead of diffusing to neighbouring locations, so that the Laplace operator in the $\bar{I}$-equation of \eqref{eq:cholera-local} is replaced by \eqref{eq:nonlocal-operator} \cite{KuniyaWang2018NARWA,Zhang2024}.
\end{itemize}
We also assume that \textbf{(H1)} $H,\alpha,\beta,b,c,m$ are continuous and strictly positive on $\bar{\Omega}$. Under these assumptions, \eqref{eq:cholera-local} becomes
\begin{equation}\label{eq:cholera-nonlocal}
\begin{cases}
\dfrac{\partial \bar{I}}{\partial t} = d_I \displaystyle\int_{\Omega} J(x - y)[\bar{I}(y,t) - \bar{I}(x,t)]\mathrm{d}y + \alpha(x)(H(x) - \bar{I})\bar{I} + \beta(x)(H(x) - \bar{I})\bar{P} - b(x)\bar{I}, \\
\dfrac{\partial \bar{P}}{\partial t} = c(x)\bar{I} - m(x)\bar{P},\\
\bar{I}(x, 0)=\bar{I}^{0}(x) \geq 0, \quad \bar{P}(x, 0)=\bar{P}^{0}(x) \geq 0,
\end{cases}
\end{equation}
Because $J$ is normalized on $\mathbb{R}^n$ while the integrals are taken over the bounded domain $\Omega$, jumps that would leave $\Omega$ are not represented and no position-dependent renormalization is introduced; the density $\bar{I}$ therefore satisfies a nonlocal Neumann condition rather than the boundary condition of \eqref{eq:cholera-local}.

The main contribution of this work is to establish a threshold framework for a spatially heterogeneous cholera system in which infected hosts disperse nonlocally while the environmental pathogen remains stationary. This combination introduces a degenerate coupling that is not covered directly by the compactness arguments commonly used for reaction--diffusion systems. An essential part of the analysis is the rigorous proof of a comparison principle for the coupled nonlocal system and a scalar maximum principle: the proofs use exponentially weighted perturbations and a first-contact argument, exploiting the nonnegativity of the dispersal kernel and the cooperative off-diagonal terms without requiring spatial differentiability. These principles provide the order estimates needed to establish positivity, biologically meaningful invariant bounds, and subsequent dynamical results. We further address the lack of compactness of the nonlocal semiflow by proving asymptotic smoothness, characterize the reproduction threshold through the associated spectral problem, and determine its limiting behavior as host dispersal becomes small or large. Together with the global extinction and endemic-stability results, this analysis clarifies how nonlocal host movement and spatial heterogeneity shape cholera persistence in a system with an immobile pathogen.

The paper is organized as follows. Section~\ref{sec:wellposedness} establishes
global well-posedness of \eqref{eq:cholera-nonlocal}, the positivity and
boundedness of solutions, the positive invariance of the biologically feasible
set, and the asymptotic smoothness of the solution semiflow. The latter yields
the existence of a connected compact global attractor (Theorems
\ref{thm:wellposedness} and~\ref{thm:asymptotic-smoothness}).
Section~\ref{sec:r0} defines the basic reproduction number of
\eqref{eq:cholera-nonlocal}, characterizes its principal eigenvalue through a
generalized eigenvalue problem (Lemma~\ref{lem:principal-eigenvalue}), relates
the sign of \(\mathcal{R}_0-1\) to the spectral bound of the linearization
(Lemma~\ref{lem:sign-of-eta}), and determines the limits of \(\mathcal{R}_0\)
as \(d_I\to0^+\) and \(d_I\to\infty\) (Theorem~\ref{thm:r0-limits}).
Section~\ref{sec:threshold} establishes the threshold dynamics, namely the
extinction of cholera (Theorem~\ref{thm:extinction}) and the global asymptotic
stability of the positive steady state (Theorem~\ref{thm:endemic-stability}),
both in the continuous function space. Section~\ref{sec:numerical} presents
Gaussian-kernel simulations that verify the threshold results and examine how
spatial heterogeneity and the transmission and shedding parameters affect
\(\mathcal R_0\). The results also show that local diffusion underestimates the
risk of disease transmission relative to nonlocal diffusion. Concluding remarks
are given in Section~\ref{sec:conclusion}.

\section{Well-posedness}\label{sec:wellposedness}

For any $\hbar \in C(\bar\Omega, \mathbb{R})$, set
\begin{align*}
\bar \hbar:&=\max_{x \in \bar\Omega}\; \hbar(x) \quad \mathrm{and} \quad \underline \hbar:=\min_{x \in \bar\Omega}\; \hbar(x).
\end{align*}
We will write $\hbar \gg 0$ to mean $\hbar(x)> 0$ for each $x\in\bar\Omega$. Let $\mathbb{Y}:=C(\bar\Omega, \mathbb{R})$ and $\mathbb{X}:=C(\bar\Omega, \mathbb{R}^2)$ be Banach spaces equipped with the supremum norms
\[
\| \varphi \|_{\mathbb{Y}}:=\sup_{x \in \Omega}|\varphi(x)| \quad \mathrm{and} \quad \|(\psi_1,\psi_2)^{\mathsf T}\|_{\mathbb{X}}\textcolor{black}{:=}\| \psi_1 \|_{\mathbb{Y}}+\| \psi_2 \|_{\mathbb{Y}},
\]
whose positive cones are represented as $\mathbb{Y}_+:=C(\bar\Omega, \mathbb{R}_+)$ and $\mathbb{X}_+:=C(\bar\Omega, \mathbb{R}^2_+)$, respectively. Define the positively invariant set $\mathbb{X}_H$ of $\mathbb{X}$ as
\[
\mathbb{X}_H := \left\{\phi=(\phi_I,\phi_P)^{\mathsf T}\in \mathbb{X}_+: 0\leq \phi_I \leq H(x), \ 0\leq \phi_P \leq \frac{c(x) H(x)}{m(x)}, \quad \forall x \in \bar{\Omega}\right\}.
\]


\subsection{Global existence, positivity and boundedness of solutions}

Define the linear mapping $\mathcal{T} : \mathbb{X} \rightarrow \mathbb{X}$ and the nonlinear mapping $\mathcal{F} : \mathbb{X} \rightarrow \mathbb{X}$ as
\[
\mathcal{T}(\phi)=
\begin{pmatrix}
    \mathcal{T}_1(\textcolor{black}{\phi_I})\\
    -m(\cdot) \phi_P(\cdot)
\end{pmatrix},
\mathcal{F}(\phi)=
\begin{pmatrix}
    \alpha(\cdot)(H(\cdot)-\phi_I(\cdot)) \phi_I(\cdot)+\beta(\cdot)(H(\cdot)-\phi_I(\cdot)) \phi_P(\cdot)\\
    c(\cdot) \phi_I(\cdot)
\end{pmatrix},
\]
where $\mathcal{T}_1: \mathbb{Y} \to \mathbb{Y}$ is given by
\[
\mathcal{T}_1(\textcolor{black}{\varphi})(x):=d_I\int_{\Omega}J(x-y)[\textcolor{black}{\varphi}(y)-\textcolor{black}{\varphi}(x)]\mathrm{d}y -\textcolor{black}{b(x) \varphi(x)}, \quad \textcolor{black}{\forall x \in \bar{\Omega},\ \varphi \in \mathbb{Y}}.
\]
Thus, we can reformulate system \eqref{eq:cholera-nonlocal} as:
\begin{equation}\label{mild}
\frac{\mathrm{d} \textbf{u}}{\mathrm{d} t}=\mathcal{T}(\textbf{u})+ \mathcal{F}(\textbf{u}), t>0, \quad \textbf{u}(0)=\phi,
\end{equation}
In addition, throughout the entire article, we further assume \begin{itemize}
\item [\textbf{(A1)}] $d_I\int_{\Omega}J(x-y)[H(y)-H(x)]\mathrm{d}y \leq b(x) H(x)$, \quad $\forall x \in \bar{\Omega}$.
\end{itemize}
\textcolor{black}{Assumption \textbf{(A1)}} has a direct interpretation in terms of the
nonlocal boundary treatment. Since the integrals in
\eqref{eq:nonlocal-operator} are taken over $\Omega$, the term
$d_I\int_\Omega J(x-y)H(y)\mathrm{d}y$ counts infected hosts arriving at $x$ from
other locations in $\Omega$, while
$d_I\int_\Omega J(x-y)H(x)\mathrm{d}y$ counts departures from $x$ to other locations
in $\Omega$. Jumps between $\Omega$ and the exterior are excluded by the
domain of integration. The difference between these two integrals is
therefore the net influx at $x$ within the habitat. When $\bar I=H$ the two
transmission terms vanish, and
\[
\partial_t\bar I=d_I\int_\Omega J(x-y)[H(y)-H(x)]\mathrm{d}y-b(x)H(x),
\]
which is nonpositive exactly when this net influx does not exceed the removal $b(x)H(x)$. If it failed at some $x_1$, the initial data $\bar I^0\equiv H$, $\bar P^0\equiv0$ would give $\partial_t\bar I(x_1,0)>0$, so $\bar I$ would exceed $H$.

The following result establishes the local existence and uniqueness of solutions to system \eqref{eq:cholera-nonlocal}.

\begin{lemma}[Local existence and uniqueness] \label{lem:local-existence} The nonlinear operator $\mathcal{F}: \mathbb{X} \to \mathbb{X}$ defined by $\mathcal{F}(\textbf{u})$ is continuously Fr\'{e}chet differentiable on $\mathbb{X}$. Consequently, for any $\textbf{u}_0 \in \mathbb{X}_H$, system \eqref{eq:cholera-nonlocal} admits a unique local solution $\textbf{u}(\cdot, t, \textbf{u}_0) \in \mathbb{X}$ for $t \in [0, t_{\max})$, where $t_{\max} \in (0, +\infty]$ denotes the maximal existence time.
\end{lemma}

\begin{proof} Following \cite{FengWangWu}, system \eqref{eq:cholera-nonlocal} with initial data $\textbf{u}_0\in \mathbb{X}_H$ can be written as:
\[
\textbf{u}(\cdot,t,\textbf{u}_0)=[T_{\mathcal{T}}(t)\textbf{u}_0](\cdot)+\int_0^t [T_{\mathcal{T}}(t-s) \mathcal{F}(\textbf{u}(\cdot, s))](\cdot)\mathrm{d}s, \quad t\in[0,t_{\max}),
\]
where $ \{T_{\mathcal{T}}(t)\}_{t\geq0} $ is a uniformly continuous semigroup generated by $\mathcal{T}$.

\emph{Claim:} $\mathcal{F}$ is continuously Fr\'{e}chet differentiable on $\mathbb{X}$.

For increment $h=(h_I,h_P)^{\mathsf T} \in \mathbb{X}$,
\begin{equation*}
\mathcal{F}(\phi+h)-\mathcal{F}(\phi)=
\begin{pmatrix}
    \alpha[(H-\phi_I)h_I-h_I\phi_I-h_I^2]+\beta[(H-\phi_I)h_P-h_I\phi_P-h_Ih_P]\\
    c h_I
\end{pmatrix}.
\end{equation*}
The candidate Fr\'{e}chet derivative $\mathcal{F}'[\phi]$ is a linear operator given by
\[
\mathcal{F}'[\phi] (h)=\left(
  \begin{pmatrix}
    [\alpha (H -\phi_I) - \alpha \phi_I - \beta \phi_P]h_I + \beta(H-\phi_I)h_P \\
    c  h_I
  \end{pmatrix}
\right).
\]
Thus
\[
\mathcal{F}(\phi+h)-\mathcal{F}(\phi)-\mathcal{F}'[\phi] (h)=\left(
  \begin{pmatrix}
    -\alpha h_I^2-\beta h_I h_P\\
    0
  \end{pmatrix}
\right):=R(\phi,h).
\]
It remains to verify the limit:
\begin{eqnarray*}
  \lim_{\|h\|_{\mathbb{X}} \to 0}\frac{\|R(\phi,h)\|_\mathbb{X}}{\|h\|_\mathbb{X}}
  &\le& \lim_{\|h\|_{\mathbb{X}} \to 0}\frac{\|-\alpha h_I^2-\beta h_I h_P\|_\mathbb{Y}}{\|h_I\|_\mathbb{Y}+\|h_P\|_\mathbb{Y}}\\
  &\le&  \lim_{\|h\|_{\mathbb{X}} \to 0}\frac{\bar{\alpha} \|h_I\|_\mathbb{Y}^2 + \bar{\beta} \| h_I \|_\mathbb{Y} \| h_P \|_\mathbb{Y} }{\|h_I\|_\mathbb{Y}+\|h_P\|_\mathbb{Y}}\\
  &\leq&  2\max\{\bar{\alpha},\bar{\beta}\} \lim_{\|h\|_{\mathbb{X}} \to 0} \|h_I\|_\mathbb{Y} \to 0.
\end{eqnarray*}
So $\mathcal{F}$ is Fr\'{e}chet differentiable on $\mathbb{X}$. In addition, for all $\phi$, $\tilde{\phi}=(\tilde{\phi}_I,\tilde{\phi}_P)^{\mathsf T} \in \mathbb{X}$,
\begin{eqnarray*}
  \| \mathcal{F}'[\phi] -\mathcal{F}'[\tilde{\phi}] \|_{op}
  &=& \sup_{\|h\|_{\mathbb{X}} \le 1}\| (\mathcal{F}'[\phi] -\mathcal{F}'[\tilde{\phi}]) (h) \|_\mathbb{X}\\
  &=&  \sup_{\|h\|_{\mathbb{X}} \le 1}
  \left\|\left(
  \begin{pmatrix}
    -2 \alpha h_I (\phi_I-\tilde{\phi}_I) - \beta h_I (\phi_P-\tilde{\phi}_P) - \beta h_P (\phi_I-\tilde{\phi}_I) \\
    0
  \end{pmatrix}
\right)\right\|_\mathbb{X}\\
  &\leq& 2\max\{2 \bar{\alpha},\bar{\beta}\}  \|
  \phi_I-\tilde{\phi}_I\|_\mathbb{Y}+\bar{\beta} \|\phi_P-\tilde{\phi}_P\|_\mathbb{Y}\\
  &\leq& 2\max\{2 \bar{\alpha},\bar{\beta}\} \left\|\phi-\tilde{\phi}\right\|_\mathbb{X},
\end{eqnarray*}
where $\|\cdot\|_{op}$ is the usual operator norm. So the \emph{Claim} holds.

To apply the semilinear existence theory, we first record that
$\mathcal{T}$ is bounded on $\mathbb{X}$. Indeed,
\[
\|\mathcal{T}\phi\|_{\mathbb{X}}
\le
\left(
2d_I\|J\|_\infty|\Omega|+\|b\|_\infty+\|m\|_\infty
\right)\|\phi\|_{\mathbb{X}}.
\]
The boundedness of $\mathcal{T}$ and the continuous Fr\'{e}chet
differentiability of $\mathcal{F}$ established above allow us to apply
\cite[Proposition 4.16]{Webb1985}. We therefore obtain a unique local solution
$\mathbf{u}(x,t,\mathbf{u}_0)$ for $x\in\bar{\Omega}$ and
$t\in[0,t_{\max})$, where $t_{\max}$ is the maximal existence time. Moreover,
this mild solution is continuously differentiable in time and satisfies
\eqref{eq:cholera-nonlocal} pointwise for $t\ge0$.
\end{proof}

We next prove that both state components stay nonnegative when the initial state belongs to \(\mathbb X_H\).

\begin{lemma}[Positivity of solutions] \label{lem:positivity} For any $\textbf{u}_0 \in \mathbb{X}_H$, the local solution $\textbf{u}(x, t, \textbf{u}_0) = (\bar{I}(x, t), \bar{P}(x, t))^{\mathsf T}$ of system \eqref{eq:cholera-nonlocal} remains non-negative on $[0, t_{\max})$. That is, $\bar{I}(\cdot, t) \ge 0$ and $\bar{P}(\cdot, t) \ge 0$ for all $t \in [0, t_{\max})$.
\end{lemma}

\begin{proof}
For any fixed $\tau \in (0, t_{\max})$, choose a parameter $\varpi > 0$ so large that
$$
\textcolor{black}{\varpi > \max_{x \in \bar{\Omega}} \bigl\{ c(x) - m(x) \bigr\}, \qquad \varpi > \bar{\alpha}\bar{H} + \bar{\beta}\bar{H} + \bar{m},}
$$
and then take $\varepsilon > 0$ so small that $\textcolor{black}{(\bar{\alpha}+\bar{\beta})\varepsilon \mathrm{e}^{\varpi\tau} < \underline{m} + \underline{b}}$.
Let
$$
\vartheta_1(x, t) = \bar{I}(x, t) + \varepsilon e^{\varpi t}\quad \mathrm{and}\quad \vartheta_2(x, t) = \bar{P}(x, t) + \varepsilon e^{\varpi t}.
$$
We show that $\vartheta_1(\cdot, t) \gg 0$ and $\vartheta_2(\cdot, t) \gg 0$ on $(0, \tau]$ by contradiction. Suppose there exist times where they vanish, and define
$$
t_0 = \min\left\{ \inf\{t \in (0, \tau] \mid \vartheta_1(x, t) = 0 \text{ for some } x \in \bar{\Omega}\}, \ \inf\{t \in (0, \tau] \mid \vartheta_2(x, t) = 0 \text{ for some } x \in \bar{\Omega}\} \right\}.
$$
\textcolor{black}{This infimum is attained because $\vartheta_i(\cdot,t)$ is continuous and $\bar\Omega$ is compact, so that $t\mapsto\min_{x\in\bar\Omega}\vartheta_i(x,t)$ is continuous.} If $t_0$ is realized by $\vartheta_1(x_1, t_0) = 0$ for some $x_1 \in \bar{\Omega}$, then for all $t \in [0, t_0)$, $\vartheta_1(\cdot, t) \gg 0$ and $\vartheta_2(\cdot, t) \gg 0$. \textcolor{black}{Substituting the $\bar{I}$- and $\bar{P}$-equations and recalling that $\vartheta_1=\bar{I}+\varepsilon \mathrm{e}^{\varpi t}$ and $\vartheta_2=\bar{P}+\varepsilon \mathrm{e}^{\varpi t}$, we obtain at $(x_1,t_0)$, where $\vartheta_1(x_1,t_0)=0$,
\[
\begin{aligned}
0\ \ge\ \frac{\partial \vartheta_1}{\partial t}(x_1,t_0)\ =\ &\, d_I\int_{\Omega}J(x_1-y)\bigl[\vartheta_1(y,t_0)-\vartheta_1(x_1,t_0)\bigr]\mathrm{d}y\\
&-\alpha(x_1)\bigl(H(x_1)+\varepsilon_0\bigr)\varepsilon_0+\beta(x_1)\bigl(H(x_1)+\varepsilon_0\bigr)\bar{P}(x_1,t_0)\\
&+b(x_1)\varepsilon_0+\varpi\varepsilon_0,
\end{aligned}
\]
where $\varepsilon_0:=\varepsilon \mathrm{e}^{\varpi t_0}$, and the left-hand inequality holds because $\vartheta_1(x_1,t)>0$ for $t<t_0$ and $\vartheta_1(x_1,t_0)=0$, so that the one-sided derivative of $t\mapsto\vartheta_1(x_1,t)$ at $t_0$ is non-positive. Since $\vartheta_1(\cdot,t_0)\ge0$ on $\bar\Omega$, the dispersal term is non-negative, and since $\bar{P}(x_1,t_0)=\vartheta_2(x_1,t_0)-\varepsilon_0\ge-\varepsilon_0$, we may continue
\[
\begin{aligned}
\frac{\partial \vartheta_1}{\partial t}(x_1,t_0)\ &\ge\ -\bigl[\alpha(x_1)+\beta(x_1)\bigr]\bigl(H(x_1)+\varepsilon_0\bigr)\varepsilon_0+b(x_1)\varepsilon_0+\varpi\varepsilon_0\\
&\ge\ \varepsilon_0\bigl[\varpi+\underline{b}-(\bar{\alpha}+\bar{\beta})(\bar{H}+\varepsilon_0)\bigr]\ >\ 0,
\end{aligned}
\]
which contradicts $0\ge\partial\vartheta_1/\partial t(x_1,t_0)$. The last strict inequality follows from the choice of $\varpi$ and from the smallness of $\varepsilon$.}

If $t_0$ is realized by $\vartheta_2(x_1, t_0) = 0$, then $\bar{P}(x_1,t_0)=-\varepsilon_0$ and
\[
\frac{\partial \vartheta_2}{\partial t}=c(x)\bar{I}-m(x)\bar{P}+\varpi\varepsilon \mathrm{e}^{\varpi t}
\textcolor{black}{= c(x)\vartheta_1(x,t)-m(x)\vartheta_2(x,t)+\bigl(\varpi+m(x)-c(x)\bigr)\varepsilon \mathrm{e}^{\varpi t}\ \ge\ -m(x)\vartheta_2(x,t),}
\]
\textcolor{black}{because $\vartheta_1\ge0$ and $\varpi>c(x)-m(x)$. Gr\"onwall's inequality therefore gives}
$\vartheta_2(x_1, t_0) \ge \vartheta_2(x_1, 0)\mathrm{e}^{-m(x_1)t_0} > 0$, another contradiction. Hence, letting $\varepsilon \to 0^+$, we secure $\bar{I}(\cdot, t) \ge 0$ and $\bar{P}(\cdot, t) \ge 0$ on $[0, \tau]$ for any $\tau < t_{\max}$.
\end{proof}

\textcolor{black}{We next prove a comparison principle for two solutions when one
lies below the other, together with a maximum principle for a single
component. These results will be used to establish upper bounds and positive
invariance.}

\begin{lemma}[Comparison principle and maximum principle]\label{lem:comparison}
\begingroup\color{black}
Let $\Omega\subset\mathbb{R}^n$ be a bounded domain, $k\in C(\bar\Omega\times\bar\Omega)$ nonnegative, and set
\[
(\mathcal N\varphi)(x):=\int_\Omega k(x,y)\bigl[\varphi(y)-\varphi(x)\bigr]\,\mathrm{d}y .
\]
Let $T_*\in(0,+\infty]$, $D\subset\mathbb R^2$, and let $f=(f_1,f_2):\bar\Omega\times D\to\mathbb R^2$ be continuous with $f(x,\cdot)\in C^1(D)$ and bounded partial derivatives.
\begin{itemize}
\item[(i)] \emph{Comparison principle.} Let $\underline u=(\underline u_1,\underline u_2)$ and $\overline u=(\overline u_1,\overline u_2)$, valued in $D$, be a sub-solution and a super-solution, that is, continuous on $\bar\Omega\times[0,T_*)$, $C^1$ in $t$, and satisfying componentwise
\[
\partial_t\underline u_1\le\mathcal N[\underline u_1]+f_1(x,\underline u),\quad \partial_t\underline u_2\le f_2(x,\underline u),\quad \partial_t\overline u_1\ge\mathcal N[\overline u_1]+f_1(x,\overline u),\quad \partial_t\overline u_2\ge f_2(x,\overline u).
\]
Assume $\underline u(\cdot,0)\le\overline u(\cdot,0)$ on $\bar\Omega$ and that, for $i=1,2$,
\[
f_i(x,\overline u)-f_i(x,\underline u)=\mu_{i1}(x,t)\,(\overline u_1-\underline u_1)+\mu_{i2}(x,t)\,(\overline u_2-\underline u_2),
\]
where $\mu_{12}\ge0$, $\mu_{21}\ge0$, and the $\mu_{ij}$ are bounded on $\bar\Omega\times[0,\tau]$ for every $\tau<T_*$. Then $\underline u\le\overline u$ on $\bar\Omega\times[0,T_*)$. The representation holds in particular when $f$ is cooperative, $\partial_{u_2}f_1\ge0$ and $\partial_{u_1}f_2\ge0$, with bounded derivatives on a convex set containing the ranges of $\underline u$ and $\overline u$.
\item[(ii)] \emph{Scalar maximum principle.} If $v$ is continuous on $\bar\Omega\times[0,T_*)$, $C^1$ in $t$, satisfies
\[
\partial_t v\ge\mathcal N[v]-g(x,t)\,v
\]
with $v(\cdot,0)\ge0$ on $\bar\Omega$ and $g$ bounded below on $\bar\Omega\times[0,\tau]$ for every $\tau<T_*$, then $v\ge0$ on $\bar\Omega\times[0,T_*)$.
\end{itemize}
\endgroup
\end{lemma}

\begin{proof}
\begingroup\color{black}
Fix $\tau\in(0,T_*)$ and set $w:=\overline u-\underline u$. Subtracting the two pairs of inequalities in (i) and using the representation of $f$ gives
\[
\partial_t w_1\ge\mathcal N[w_1]+\mu_{11}w_1+\mu_{12}w_2,\qquad \partial_t w_2\ge \mu_{21}w_1+\mu_{22}w_2,\qquad w(\cdot,0)\ge0,
\]
so it suffices to prove $w\ge0$ on $\bar\Omega\times[0,T_*)$.

Set
\[
\Lambda:=\max_{i,j}\sup_{\bar\Omega\times[0,\tau]}|\mu_{ij}|,\qquad K:=2\Lambda,\qquad \tilde{w}_i:=\mathrm{e}^{-Kt}w_i,\qquad \tilde{w}_i^\varepsilon:=\tilde{w}_i+\varepsilon \mathrm{e}^{\lambda t},
\]
with $\lambda>\lambda_0:=\sup_{\bar\Omega\times[0,\tau]}\{\mu_{11}+\mu_{12}-K,\ \mu_{21}+\mu_{22}-K\}$, so that
\[
\lambda+K-\mu_{11}-\mu_{12}>0,\qquad \lambda+K-\mu_{21}-\mu_{22}>0,\qquad \mu_{11}-K\le-\Lambda,\qquad \mu_{22}-K\le-\Lambda .
\]
Substituting $\tilde{w}_i=\tilde{w}_i^\varepsilon-\varepsilon \mathrm{e}^{\lambda t}$ and using $k\ge0$, $\mu_{12}\ge0$, $\mu_{21}\ge0$ gives
\[
\partial_t\tilde{w}_1^\varepsilon\ge\int_\Omega k(x,y)\bigl[\tilde{w}_1^\varepsilon(y,t)-\tilde{w}_1^\varepsilon(x,t)\bigr]\mathrm{d}y+(\mu_{11}-K)\tilde{w}_1^\varepsilon+\mu_{12}\tilde{w}_2^\varepsilon+\varepsilon \mathrm{e}^{\lambda t}\bigl[\lambda+K-\mu_{11}-\mu_{12}\bigr],
\]
\[
\partial_t\tilde{w}_2^\varepsilon\ge \mu_{21}\tilde{w}_1^\varepsilon+(\mu_{22}-K)\tilde{w}_2^\varepsilon+\varepsilon \mathrm{e}^{\lambda t}\bigl[\lambda+K-\mu_{21}-\mu_{22}\bigr].
\]

We claim that $\tilde{w}^\varepsilon>0$ on
$\bar\Omega\times[0,\tau]$. Suppose not. Since
$\tilde{w}^\varepsilon(\cdot,0)\ge\varepsilon>0$, there are
$t_*\in(0,\tau]$, $i\in\{1,2\}$ and $x_*\in\bar\Omega$ such that
\[
\tilde{w}_i^\varepsilon(x_*,t_*)=0,
\qquad
\tilde{w}^\varepsilon\ge0
\ \text{on}\ \bar\Omega\times[0,t_*].
\]

If \(i=1\), then
\[
\tilde{w}_1^\varepsilon(x_*,t_*)=0,
\qquad
\tilde{w}_1^\varepsilon(\cdot,t_*)\ge0,
\qquad
\mu_{12}\tilde{w}_2^\varepsilon(x_*,t_*)\ge0.
\]
Therefore,
\[
\begin{aligned}
\partial_t\tilde{w}_1^\varepsilon(x_*,t_*)
&\ge
\int_\Omega k(x_*,y)
\bigl[
\tilde{w}_1^\varepsilon(y,t_*)
-\tilde{w}_1^\varepsilon(x_*,t_*)
\bigr]\,\mathrm{d}y\\
&\quad
+\mu_{12}\tilde{w}_2^\varepsilon(x_*,t_*)
+\varepsilon \mathrm{e}^{\lambda t_*}
\bigl[\lambda+K-\mu_{11}-\mu_{12}\bigr]
>0.
\end{aligned}
\]

If \(i=2\), then
\[
\tilde{w}_2^\varepsilon(x_*,t_*)=0,
\qquad
\mu_{21}\tilde{w}_1^\varepsilon(x_*,t_*)\ge0.
\]
Therefore,
\[
\partial_t\tilde{w}_2^\varepsilon(x_*,t_*)
\ge
\mu_{21}\tilde{w}_1^\varepsilon(x_*,t_*)
+\varepsilon \mathrm{e}^{\lambda t_*}
\bigl[\lambda+K-\mu_{21}-\mu_{22}\bigr]
>0.
\]

Thus, in either case,
\[
\partial_t\tilde{w}_i^\varepsilon(x_*,t_*)>0.
\]
On the other hand,
$\tilde{w}_i^\varepsilon(x_*,t)\ge
\tilde{w}_i^\varepsilon(x_*,t_*)=0$ for
$t\in[0,t_*]$ implies
$\partial_t\tilde{w}_i^\varepsilon(x_*,t_*)\le0$, a contradiction.
Hence $\tilde{w}^\varepsilon>0$ on
$\bar\Omega\times[0,\tau]$. Letting $\varepsilon\to0^+$ gives
$\tilde{w}\ge0$, that is, $w\ge0$. Since
$\tau\in(0,T_*)$ is arbitrary, $w\ge0$ on
$\bar\Omega\times[0,T_*)$.

Finally, assertion (ii) is the special case $\mu_{12}=\mu_{21}=\mu_{22}=0$ and $\mu_{11}=-g$. Its hypothesis $\inf_{\bar\Omega\times[0,\tau]}g>-\infty$ gives $\sup_{\bar\Omega\times[0,\tau]}(-g)<+\infty$, hence $\lambda_0<+\infty$, and the same argument applies to the scalar inequality for $v$.
\endgroup
\end{proof}

\textcolor{black}{Specializing the general comparison principle to the reaction terms of the cholera system \eqref{eq:cholera-nonlocal} gives the following comparison result.}

\begin{corollary}\label{cor:comparison-cholera}
\begingroup\color{black} Take $k(x,y):=d_IJ(x-y)$, so that $\mathcal N$ is the nonlocal dispersal of \eqref{eq:cholera-nonlocal}, and let
$$
f_1(x,\bar I,\bar P)=\alpha(x)(H(x)-\bar I)\bar I+\beta(x)(H(x)-\bar I)\bar P-b(x)\bar I,
$$
$$
f_2(x,\bar I,\bar P)=c(x)\bar I-m(x)\bar P.
$$
If $\mathbf u_1=(\bar I_1,\bar P_1)^{\mathsf T}$ and $\mathbf u_2=(\bar I_2,\bar P_2)^{\mathsf T}$ are two solutions of \eqref{eq:cholera-nonlocal} defined on $\bar\Omega\times[0,T_*)$, with $\bar I_1(\cdot,0)\ge\bar I_2(\cdot,0)$, $\bar P_1(\cdot,0)\ge\bar P_2(\cdot,0)$ on $\bar\Omega$ and $\bar I_2\le H$ on $\bar\Omega\times[0,T_*)$, then $\bar I_1\ge\bar I_2$ and $\bar P_1\ge\bar P_2$ on $\bar\Omega\times[0,T_*)$. \endgroup
\end{corollary}

\begin{proof}
\begingroup\color{black} With $w_I=\bar I_1-\bar I_2$ and $w_P=\bar P_1-\bar P_2$ one has
$$ f_1(x,\mathbf u_1)-f_1(x,\mathbf u_2)=\bigl[\alpha(x)(H-\bar I_1-\bar I_2)-\beta(x)\bar P_1-b(x)\bigr]w_I+\beta(x)\bigl(H(x)-\bar I_2\bigr)w_P, $$
$$ f_2(x,\mathbf u_1)-f_2(x,\mathbf u_2)=c(x)w_I-m(x)w_P, $$
so the representation required in Lemma \ref{lem:comparison}(i) holds, with $w_1=w_I$, $w_2=w_P$ and $\mu_{11}=\alpha(H-\bar I_1-\bar I_2)-\beta\bar P_1-b$, $\mu_{12}=\beta(H-\bar I_2)$, $\mu_{21}=c$ and $\mu_{22}=-m$. These coefficients are bounded on $\bar\Omega\times[0,\tau]$ for every $\tau<T_*$, because the solutions are continuous there, and $\mu_{12}\ge0$, $\mu_{21}\ge0$ since $\bar I_2\le H$ and $c>0$. Lemma \ref{lem:comparison}(i) therefore applies.
\endgroup
\end{proof}

This comparison result provides the order-preserving property needed to derive upper bounds for the infected-host and pathogen densities.

\begin{lemma}[Boundedness and Invariance] \label{lem:invariance} Suppose
Assumption \textbf{(A1)} holds. If $\textbf{u}_0 \in \mathbb{X}_H$, then the
local solution $\textbf{u}(\cdot, t, \textbf{u}_0) = (\bar{I}(x, t),
\bar{P}(x, t))^{\mathsf T}$ satisfies $\textbf{u}(\cdot, t, \textbf{u}_0) \in
\mathbb{X}_H$ for all $t \in [0, t_{\max})$. That is, $\mathbb{X}_H$ is
positively invariant under system \eqref{eq:cholera-nonlocal}.
\end{lemma}

\begin{proof}

First, we analyze $Z(x, t) := H(x) - \bar{I}(x, t)$. Differentiating $Z$ with
respect to $t$ and using Assumption \textbf{(A1)} yields
\begin{align*}
\frac{\partial Z(x, t)}{\partial t} &= d_I \int_{\Omega} J(x-y) [Z(y,t) - Z(x, t)] \mathrm{d}y - (\alpha\bar{I} + \beta\bar{P} + b)Z \\
&\quad + d_I \int_{\Omega} J(x-y)[H(x) - H(y)]\mathrm{d}y + b(x)H(x) \\
&\ge d_I \int_{\Omega} J(x-y)[Z(y, t) - Z(x, t)] \mathrm{d}y - (\alpha(x)\bar{I} + \beta(x)\bar{P} + b(x)) Z.
\end{align*}
\textcolor{black}{Since $Z(\cdot,0)=H-\bar I^0\ge0$ on $\bar\Omega$ (as $\mathbf u_0\in\mathbb{X}_H$), Lemma \ref{lem:comparison} \textcolor{black}{(ii)} gives} $Z(x, t) \ge 0$, which implies $\bar{I}(x, t) \le H(x)$ for all $(x, t) \in \bar{\Omega} \times [0, t_{\max})$.  Applying this upper bound to the $\bar{P}$-equation of \eqref{eq:cholera-nonlocal} leads to
$$
\frac{\partial \bar{P}}{\partial t} \le c(x)H(x) - m(x)\bar{P}, \quad (x, t) \in \Omega \times (0, t_{\max}).
$$
Comparison arguments show that $\bar{P}(x, t) \le P_1(x, t)$, where $P_1(x, t)$ is the solution of $\frac{\partial \bar{P}}{\partial t} = c(x)H(x) - m(x)\bar{P}$, with $P_1(x, 0) = \bar{P}^0(x)$, yielding $$ \bar{P}(x, t) \le \left[ \bar{P}^0(x) - \frac{c(x)H(x)}{m(x)} \right] e^{-m(x)t} + \frac{c(x)H(x)}{m(x)} \le \frac{c(x)H(x)}{m(x)}, \quad (x, t) \in \Omega \times (0, t_{\max}), $$ due to $\textbf{u}_0 \in \mathbb{X}_H$. Thus, the solution $\textbf{u}(\cdot, t, \textbf{u}_0)$ remains bounded and\textcolor{black}{, since $\bar I\ge0$ and $\bar P\ge0$ by Lemma \ref{lem:positivity},} belongs to $\mathbb{X}_H$ for all $t \in [0, t_{\max})$.
\end{proof}

\textcolor{black}{Since \(\mathbb X_H\) is bounded, this positive invariance rules
out finite-time blow-up. The continuation argument, together with the
preceding lemmas, now yields the following global well-posedness result.}

\begin{theorem}[Well-posedness]\label{thm:wellposedness}
If Assumption \textbf{(A1)} holds, then for every
$\mathbf u_0\in\mathbb{X}_H$, system \eqref{eq:cholera-nonlocal} admits a
unique global solution $\mathbf u(\cdot,t,\mathbf u_0)\in\mathbb{X}_H$ for
$t\in[0,\infty)$. Moreover, the associated solution map defines a continuous
semiflow on $\mathbb{X}_H$.
\end{theorem}

\begin{proof}
\begingroup\color{black}
By Lemma~\ref{lem:local-existence}, the solution exists and is unique on a
maximal interval \([0,t_{\max})\). Suppose that \(t_{\max}<\infty\). The
blow-up alternative for \eqref{eq:cholera-nonlocal} then forces
\[
\|\mathbf u(\cdot,t)\|_{\mathbb X}\to+\infty
\qquad\text{as }t\uparrow t_{\max}.
\]
By Lemma~\ref{lem:invariance},
$\mathbf u(\cdot,t,\mathbf u_0)\in\mathbb X_H$ for all
\(t<t_{\max}\). Since \(\mathbb X_H\) is bounded, this contradicts the
blow-up alternative and therefore yields \(t_{\max}=\infty\).

For \(t\ge0\) and \(\phi\in\mathbb X_H\), define
\[
\Theta_t\phi:=\mathbf u(\cdot,t,\phi).
\]
We first show that \(\{\Theta_t\}_{t\ge0}\) is locally Lipschitz in the
initial data. Let \(\phi,\psi\in\mathbb X_H\), fix \(T>0\), and set
\[
w(t):=\Theta_t\phi-\Theta_t\psi.
\]
In view of the time differentiability established in
Lemma~\ref{lem:local-existence}, subtracting
\eqref{eq:cholera-nonlocal} written for the two solutions gives
\[
\frac{\mathrm{d} w}{\mathrm{d}t}
=
\mathcal T w
+\mathcal F(\Theta_t\phi)-\mathcal F(\Theta_t\psi).
\]
On \(0\le t\le T\), the solutions remain in the bounded set
\(\mathbb X_H\). Let \(L_{\mathcal F}\) denote the Lipschitz constant of
\(\mathcal F\) on \(\mathbb X_H\). Then
\[
\left\|\frac{\mathrm{d} w}{\mathrm{d}t}\right\|_{\mathbb X}
\le
\bigl(\|\mathcal T\|+L_{\mathcal F}\bigr)
\|w(t)\|_{\mathbb X}.
\]
Integrating and applying Gr\"onwall's inequality gives
\[
\|w(t)\|_{\mathbb X}
\le
\mathrm{e}^{(\|\mathcal T\|+L_{\mathcal F})t}
\|\phi-\psi\|_{\mathbb X},
\qquad 0\le t\le T.
\]
Consequently,
\begin{equation}\label{semiflow}
\sup_{0\le t\le T}
\|\Theta_t\phi-\Theta_t\psi\|_{\mathbb X}
\le
\mathrm{e}^{(\|\mathcal T\|+L_{\mathcal F})T}
\|\phi-\psi\|_{\mathbb X}.
\end{equation}

It is easy to see that
\[
(t,\phi)\longmapsto\Theta_t\phi
\]
is continuous on \([0,\infty)\times\mathbb X_H\), so
\(\{\Theta_t\}_{t\ge0}\) is a continuous semiflow on \(\mathbb X_H\).
\endgroup
\end{proof}

\subsection{Asymptotic Smoothness of the Semiflow}
Having established the continuous semiflow
\(\{\Theta_t\}_{t\ge0}\) on \(\mathbb X_H\), we now prove its asymptotic
smoothness. Let
\[
  \Phi(x,\textcolor{black}{\bar I},\textcolor{black}{\bar P}):=\alpha(x)(H(x)-\textcolor{black}{\bar I})\textcolor{black}{\bar I}+\beta(x)(H(x)-\textcolor{black}{\bar I})\textcolor{black}{\bar P} .
\]
Since $\alpha$, $\beta$ and $H$ are continuous on the compact set $\bar\Omega$ and $(\textcolor{black}{\bar I},\textcolor{black}{\bar P})$ ranges over the bounded set $\mathbb{X}_H$, the partial derivatives of $\Phi$ with respect to the state variables are uniformly bounded. Hence $\Phi$ is Lipschitz continuous with respect to $(\textcolor{black}{\bar I},\textcolor{black}{\bar P})$ uniformly in $x$, with the Lipschitz constant
\begin{equation}\label{eq:Lphi}
  L_\Phi:=\sup_{x\in\bar\Omega}\ \sup_{\textcolor{black}{0\le \bar I\le H(x),\ 0\le \bar P\le \frac{c(x)H(x)}{m(x)}}}\max\left\{
    \Bigl|\frac{\partial\Phi}{\partial \textcolor{black}{\bar I}}\Bigr|,
    \Bigl|\frac{\partial\Phi}{\partial \textcolor{black}{\bar P}}\Bigr|\right\}
\end{equation}
taken with respect to the norm of $\mathbb{X}$, that is,
\[
  |\Phi(x,\textcolor{black}{\bar I_1},\textcolor{black}{\bar P_1})-\Phi(x,\textcolor{black}{\bar I_2},\textcolor{black}{\bar P_2})|
  \le L_\Phi\bigl(|\textcolor{black}{\bar I_1}-\textcolor{black}{\bar I_2}|+|\textcolor{black}{\bar P_1}-\textcolor{black}{\bar P_2}|\bigr)
\]
for all $x\in\bar\Omega$ and all $(\textcolor{black}{\bar I_1},\textcolor{black}{\bar P_1}),(\textcolor{black}{\bar I_2},\textcolor{black}{\bar P_2})$ with $\textcolor{black}{0\le \bar I_j\le H(x),\ 0\le \bar P_j\le \frac{c(x)H(x)}{m(x)}}$ for $j=1,2$.

\textcolor{black}{In addition to Assumption \textbf{(A1)}, we require Assumption
\textbf{(A2)} in the proof of Theorem \ref{thm:asymptotic-smoothness}.} Here
and below $a(x):=d_I\int_{\Omega}J(x-y)\,\mathrm{d}y$ is the total jump
intensity at $x$ and $\underline a:=\min_{x\in\bar\Omega}a(x)$.
\begin{itemize}
\item [\textbf{(A2)}]
$
\underline a+\underline b
>
L_\Phi\left(1+\frac{\bar c}{\underline m}\right).
$
\end{itemize}
Here \(\underline a+\underline b\) is a lower bound on the loss of infected hosts through dispersal, recovery and disease-induced death.
The parameter \(L_\Phi\) bounds the change in the infection-generation term caused by a unit change in either \(I\) or \(P\). The ratio \(\bar c/\underline m\) bounds the maximum pathogen response to a change in infected hosts. Infected hosts produce pathogen at rate at most \(\bar c\), and pathogen decays at rate at least \(\underline m\). Therefore, the largest possible change in infection generation caused by a perturbation in \(I\) is bounded by $L_\Phi\left(1+\frac{\bar c}{\underline m}\right)$.
\textcolor{black}{Assumption \textbf{(A2)}} is sufficient for the noncompactness
estimates in the proof of Theorem~\ref{thm:asymptotic-smoothness}. In
particular, \textcolor{black}{Assumption \textbf{(A2)}} can be satisfied in the
endemic regime. For the coefficients of Section~\ref{sec:numerical},
\textcolor{black}{Assumption \textbf{(A2)}} holds as soon as
\[
\underline a
>
L_\Phi(1+\bar c/\underline m)-\underline b
=
0.6575,
\]
that is, for \(d_I>1.315\) when \(\sigma=0.20\). Since
\(\mathcal R_0>1\) for \(d_I<d_I^*(0.20)=8.199\),
\textcolor{black}{Assumption \textbf{(A2)}} holds on the non-empty interval
\[
1.315<d_I<8.199
\]
of dispersal rates in the endemic regime. Further details are given in
Section~\ref{subsec:sim-scheme}.

\begin{theorem}\label{thm:asymptotic-smoothness} Assume that
\textcolor{black}{Assumptions \textbf{(A1)} and \textbf{(A2)}} hold. Then the
solution semiflow $\{\Theta_t\}_{t\ge0}$ is asymptotically smooth on
$\mathbb{X}_H$.
\end{theorem}

\begin{proof} Let $B\subset\mathbb{X}_H$ be bounded. Recall that, for a bounded set $A\subset C(\bar\Omega)$, the Kuratowski measure of noncompactness of $A$ is
$$
\textcolor{black}{\nu(A):=\inf\bigl\{\varepsilon>0:\ A\ \text{has a finite cover by sets of diameter}\ \le\varepsilon\bigr\}},
$$
the diameter being taken with respect to the supremum norm
$\|\cdot\|_{\mathbb{Y}}$. On
$\mathbb{X}=C(\bar\Omega,\mathbb{R}^2)$, equipped with the norm
$\|(\psi_1,\psi_2)\|_{\mathbb{X}}
=\|\psi_1\|_{\mathbb{Y}}+\|\psi_2\|_{\mathbb{Y}}$, the same definition is
used. Let
\[
  \pi_I(\psi_I,\psi_P):=\psi_I,
  \qquad
  \pi_P(\psi_I,\psi_P):=\psi_P
\]
be the two component projections. For a bounded set $B\subset\mathbb X_H$,
write
\[
  \pi_IB:=\{\pi_I\phi:\ \phi\in B\},
  \qquad
  \pi_PB:=\{\pi_P\phi:\ \phi\in B\}.
\]
Then
\[
\nu(B)\le\nu(\pi_IB)+\nu(\pi_PB).
\]

We show that $\textcolor{black}{\nu}(\Theta_t(B))\to0$ as $t\to\infty$. Let
\[
  \mathsf K[I](x):=\int_{\Omega}J(x-y)I(y)\,\mathrm{d}y .
\]
According to the Duhamel formula, the solution of \eqref{eq:cholera-nonlocal} satisfies the following form:
\begin{equation}\label{eq:B-duhamel}
\begin{aligned}
  \textcolor{black}{\bar{I}}(t)&=\mathrm{e}^{-(a+b)t}\textcolor{black}{\bar{I}^0}
  +\int_0^te^{-(a+b)(t-s)}\Bigl(d_I\mathsf K[\textcolor{black}{\bar{I}}(s)]+\Phi(\cdot,\textcolor{black}{\bar{I}}(s),\textcolor{black}{\bar{P}}(s))\Bigr)
  \,\mathrm{d}s,\\
  \textcolor{black}{\bar{P}}(t)&=\mathrm{e}^{-mt}\textcolor{black}{\bar{P}^0}+\int_0^te^{-m(t-s)}c\,\textcolor{black}{\bar{I}}(s)\,\mathrm{d}s .
\end{aligned}
\end{equation}

\noindent
We first prove that the convolution gain maps bounded subsets of
\(\mathbb X_H\) into a uniformly relatively compact set. It is easy to see
that
$\textcolor{black}{|\mathsf K[I]|\le\bar H\int_\Omega J(x-y)\,\mathrm{d}y\le\bar H}$
with $\|I\|_{\mathbb{Y}}\le\bar H$. By the Lipschitz continuity of $J$, with
constant $L_J$, for all $x,z\in\bar\Omega$,
\[
  |\mathsf K[I](x)-\mathsf K[I](z)|
  \le\int_{\Omega}|J(x-y)-J(z-y)|\,|I(y)|\,\mathrm{d}y
  \le L_J|\Omega|\bar H|x-z| .
\]
\textcolor{black}{By the Arzel\`a--Ascoli theorem, the estimates above imply that $\mathsf K$ maps the ball $\{I\in\mathbb Y:\|I\|_{\mathbb Y}\le\bar H\}$ into a relatively compact subset of $C(\bar\Omega)$. Since $\bar I(s,\varphi)\le H\le\bar H$ for all $s\ge0$ and $\varphi\in\mathbb X_H$, the images $\mathsf K[\bar I(s,\varphi)]$ all lie in that single relatively compact set, which does not depend on $s$ or on $\varphi$.}

\medskip
\begingroup\color{black}
\noindent
Next, we establish the uniform time regularity required by the set-integral
estimate.
We apply the standard set-integral estimate for the Kuratowski measure stated
and proved in \ref{app:nu-integral}. Its hypotheses require uniform
boundedness, uniform Lipschitz continuity in time and integrability of the
measure along the parametrized family. Uniform boundedness follows from
\(\mathbb X_H\).

By the time differentiability established in Lemma~\ref{lem:local-existence}
and~\eqref{mild}, we have, for \(0\le h\le T\),
\[
\Theta_h\varphi-\varphi
=
\int_0^h
\bigl[
\mathcal T(\Theta_s\varphi)
+
\mathcal F(\Theta_s\varphi)
\bigr]\,\mathrm{d}s.
\]
Both \(\mathcal T\) and \(\mathcal F\) are bounded on the forward invariant
and bounded set \(\mathbb X_H\). Set
\[
C_0
:=
\sup_{\mathbf u\in\mathbb X_H}
\left(
\|\mathcal T\mathbf u\|_{\mathbb X}
+
\|\mathcal F(\mathbf u)\|_{\mathbb X}
\right)
<
\infty.
\]
Then \(C_0\) is independent of \(h\) and \(\varphi\), and
\[
\|\Theta_h\varphi-\varphi\|_{\mathbb X}
\le
C_0h,
\qquad
0\le h\le T,\quad \varphi\in\mathbb X_H.
\]

Now let \(0\le s_1<s_2\le T\). By the semiflow property and
\eqref{semiflow},
\[
\begin{aligned}
&\|\Theta_{s_2}\varphi-\Theta_{s_1}\varphi\|_{\mathbb X}
=
\left\|
\Theta_{s_1}
\bigl(
\Theta_{s_2-s_1}\varphi
\bigr)
-
\Theta_{s_1}\varphi
\right\|_{\mathbb X} \\
\le\, & C_0\mathrm{e}^{(\|\mathcal T\|+L_{\mathcal F})s_1} (s_2-s_1) \le L_\Theta(s_2-s_1),\qquad
\varphi\in\mathbb X_H,\quad 0\le s_1<s_2\le T,
\end{aligned}
\]
where
\[
L_\Theta
=
C_0\mathrm{e}^{(\|\mathcal T\|+L_{\mathcal F})T}.
\]
In particular, \(s\mapsto\Theta_s\varphi\) is uniformly Lipschitz in
\([0,T]\), independently of \(\varphi\in\mathbb X_H\).


Recall that \(\pi_I\) and \(\pi_P\) are the component projections. For
\(\mathbf u=(\bar I_1,\bar P_1)\) and
\(\mathbf v=(\bar I_2,\bar P_2)\),
\[
\begin{aligned}
\|\pi_I\mathbf u-\pi_I\mathbf v\|_{\mathbb Y}
&=
\|\bar I_1-\bar I_2\|_{\mathbb Y}\\
&\le
\|\bar I_1-\bar I_2\|_{\mathbb Y}
+
\|\bar P_1-\bar P_2\|_{\mathbb Y}
=
\|\mathbf u-\mathbf v\|_{\mathbb X},
\end{aligned}
\]
and similarly
\[
\|\pi_P\mathbf u-\pi_P\mathbf v\|_{\mathbb Y}
\le
\|\mathbf u-\mathbf v\|_{\mathbb X}.
\]
Thus each projection is nonexpansive. It therefore cannot increase the
Hausdorff distance between the images of \(B\), so
\[
\begin{aligned}
d_H\left(
\pi_I\Theta_{s_2}(B),
\pi_I\Theta_{s_1}(B)
\right)
&\le
L_\Theta|s_2-s_1|,\\
d_H\left(
\pi_P\Theta_{s_2}(B),
\pi_P\Theta_{s_1}(B)
\right)
&\le
L_\Theta|s_2-s_1|.
\end{aligned}
\]
Since the Kuratowski measure is Lipschitz with respect to the Hausdorff
distance,
\[
|\nu(A)-\nu(A')|
\le
2d_H(A,A'),
\]
the functions
\[
s\mapsto\nu_I(s)
:=
\nu\bigl(\pi_I\Theta_s(B)\bigr),
\qquad
s\mapsto\nu_P(s)
:=
\nu\bigl(\pi_P\Theta_s(B)\bigr)
\]
are Lipschitz on \([0,T]\). They are therefore Riemann integrable.

It remains to verify the common time-Lipschitz property of the integrands in \eqref{eq:B-duhamel}. For fixed \(t>0\),
\[
s\mapsto \mathrm{e}^{-(a+b)(t-s)},
\qquad
s\mapsto \mathrm{e}^{-m(t-s)}
\]
are bounded and Lipschitz. The maps
\[
s\mapsto
d_I\mathsf K[\bar I(s,\varphi)],
\qquad
s\mapsto
c\,\bar I(s,\varphi)
\]
are Lipschitz because \(\mathsf K\) is bounded and
\(s\mapsto\Theta_s\varphi\) is Lipschitz. Likewise,
\[
s\mapsto
\Phi\bigl(
\bar I(s,\varphi),
\bar P(s,\varphi)
\bigr)
\]
is Lipschitz because \(\Phi\) is Lipschitz on \(\mathbb X_H\). Hence all integrands in
\eqref{eq:B-duhamel} satisfy the same time-Lipschitz estimate, with a constant
\(L'\) independent of \(\varphi\in B\).

The preceding time estimate allows us to control the noncompactness of every
term in \eqref{eq:B-duhamel}. By
Appendix~\ref{lem:nu-set-integral}, for the \(\bar I\)-equation in
\eqref{eq:B-duhamel}, we have
\[
\begin{aligned}
&\nu\bigl(\{\mathrm{e}^{-(a+b)t}\varphi_I:\varphi\in B\}\bigr)\le \mathrm{e}^{-(\underline a+\underline b)t}\nu_I(0),\\
&\nu\Bigl\{\int_0^te^{-(a+b)(t-s)}d_I\mathsf K[\bar I(s)]\,\mathrm{d}s\Bigr\}=0,\\
&\nu\Bigl\{\int_0^te^{-(a+b)(t-s)}\Phi(\cdot,\bar I(s),\bar P(s))\,\mathrm{d}s\Bigr\}\le L_\Phi\int_0^te^{-(\underline a+\underline b)(t-s)}\bigl(\nu_I(s)+\nu_P(s)\bigr)\,\mathrm{d}s,
\end{aligned}
\]
Adding the three, and treating the $\bar{P}$-equation of \eqref{eq:B-duhamel} in the same way gives
\endgroup
\begin{equation}\label{eq:nu-closed-system}
\begin{aligned}
  \textcolor{black}{\nu_I}(t)&\le \mathrm{e}^{-(\underline a+\underline b)t}\textcolor{black}{\nu_I}(0)
  +L_\Phi\int_0^te^{-(\underline a+\underline b)(t-s)}
  \bigl(\textcolor{black}{\nu_I}(s)+\textcolor{black}{\nu_P}(s)\bigr)\,\mathrm{d}s,\\
  \textcolor{black}{\nu_P}(t)&\le \mathrm{e}^{-\underline mt}\textcolor{black}{\nu_P}(0)
  +\bar c\int_0^te^{-\underline m(t-s)}\textcolor{black}{\nu_I}(s)\,\mathrm{d}s .
\end{aligned}
\end{equation}
\textcolor{black}{With $w(t)=\bigl(\nu_I(t),\nu_P(t)\bigr)^{\mathsf T}$, the system \eqref{eq:nu-closed-system} reads $w\le g+\mathsf Vw$, where}
\[
\begin{aligned}
g(t)&=\Bigl(\mathrm{e}^{-(\underline a+\underline b)t}\nu_I(0),\,\mathrm{e}^{-\underline mt}\nu_P(0)\Bigr)^{\mathsf T},\\
(\mathsf V\nu)_I(t)&=L_\Phi\int_0^te^{-(\underline a+\underline b)(t-s)}\bigl(\nu_I(s)+\nu_P(s)\bigr)\,\mathrm{d}s,\\
(\mathsf V\nu)_P(t)&=\bar c\int_0^te^{-\underline m(t-s)}\nu_I(s)\,\mathrm{d}s .
\end{aligned}
\]

\medskip
Define
\[
\mathsf M
=
\begin{pmatrix}
L_\Phi-\underline a-\underline b & L_\Phi\\
\bar c & -\underline m
\end{pmatrix}.
\]
The operator \(\mathsf V\) in \eqref{eq:nu-closed-system} has a
nonnegative Volterra kernel and is bounded on every finite time interval.
Hence \(I-\mathsf V\) is invertible and its inverse is positive. Comparing
\(w\le g+\mathsf Vw\) with the linear equation
\(z'=\mathsf Mz\), \(z(0)=w(0)\), whose solution is
\(z=\mathrm{e}^{\mathsf Mt}w(0)\), gives
\[
w(t)\le \mathrm{e}^{\mathsf Mt}w(0),
\qquad t\ge0.
\]
By Assumption \textbf{(A2)},
\[
\det\mathsf M
=
(\underline a+\underline b-L_\Phi)\underline m
-L_\Phi\bar c
>0,\qquad \operatorname{tr}\mathsf M
=
L_\Phi-\underline a-\underline b-\underline m
<0.
\]
Therefore, \(\mathsf M\) is Hurwitz. There exist constants \(K_0\ge1\) and
\(\varrho>0\) such that
\[
\|\mathrm{e}^{\mathsf Mt}\|\le K_0\mathrm{e}^{-\varrho t}.
\]
Combining this estimate with
\(w(t)\le \mathrm{e}^{\mathsf Mt}w(0)\) and
\(\nu(\Theta_t(B))\le\nu_I(t)+\nu_P(t)\) gives
\[
\nu(\Theta_t(B))
\le
K_0\mathrm{e}^{-\varrho t}
\bigl(\nu_I(0)+\nu_P(0)\bigr).
\]

\begingroup\color{black}
Finally, by the standard asymptotic-smoothness criterion (see, e.g.,
\cite{Zhao2017}), it suffices to prove that
\[
\nu(\Theta_t(B))\longrightarrow0
\qquad\text{as }t\to\infty
\]
for every bounded positively invariant set \(B\subset\mathbb X_H\). Let now \(B\) be bounded and forward invariant, that is,
\(\Theta_t(B)\subset B\) for all \(t\ge0\).
The preceding decay estimate applies to it, since it holds for every
bounded set. Then
\(\Theta_{s+t}(B)=\Theta_s(\Theta_tB)\subset\Theta_s(B)\)
for all \(s,t\ge0\), so that the sets \(\Theta_t(B)\) and their closures
decrease with \(t\). Since \(\Theta_t(B)\subset\Theta_\tau(B)\) for
\(t\ge\tau\), this gives
\(\bigcup_{t\ge\tau}\Theta_t(B)=\Theta_\tau(B)\) and hence
\[
  \omega(B)=\bigcap_{\tau\ge0}\overline{\bigcup_{t\ge\tau}\Theta_t(B)}=\bigcap_{\tau\ge0}\overline{\Theta_\tau(B)}
  \subset\overline{\Theta_\tau(B)}
  \qquad\text{for every}\ \tau\ge0,
\]
so that $\nu\bigl(\omega(B)\bigr)\le\nu\bigl(\Theta_\tau(B)\bigr)$.
Letting \(\tau\to\infty\) and invoking the preceding decay estimate gives
\[
  \nu\bigl(\omega(B)\bigr)\le\lim_{\tau\to\infty}K_0\mathrm{e}^{-\varrho\tau}\bigl(\nu_I(0)+\nu_P(0)\bigr)=0 .
\]
Thus \(\omega(B)\) is totally bounded. Since it is closed in the complete space
\(\mathbb X\), it is compact. The preceding estimate holds for every bounded
\(B\subset\mathbb X_H\), and therefore the sufficient criterion recalled above
is satisfied. Hence
\(\{\Theta_t\}_{t\ge0}\) is asymptotically smooth on \(\mathbb X_H\).
\endgroup
\end{proof}

Since \(\mathbb X_H\) is bounded and positively invariant, the standard
existence theorem for global attractors of asymptotically smooth semiflows
(see, e.g., \cite{Zhao2017}) yields a compact global attractor
\(\mathcal A\subset\mathbb X_H\) that attracts \(\mathbb X_H\).
\textcolor{black}{We now justify the connectedness of \(\mathcal A\).
Suppose that \(\mathcal A\) were disconnected and write
\(\mathcal A=\mathcal A_1\cup\mathcal A_2\) with
\(\mathcal A_1,\mathcal A_2\) nonempty, disjoint and compact. Choose
disjoint open neighborhoods \(U_1\) and \(U_2\) of these two sets. Since
\(\mathcal A\) attracts \(\mathbb X_H\), for all sufficiently large \(t\),
\[
\Theta_t(\mathbb X_H)\subset U_1\cup U_2.
\]
The set \(\mathbb X_H\) is convex and hence connected, so its continuous
image \(\Theta_t(\mathbb X_H)\) is connected. Consequently, for each such
\(t\), it must lie entirely in \(U_1\) or entirely in \(U_2\).
However, \(\mathcal A\) is invariant and contained in \(\mathbb X_H\), so
\[
\mathcal A=\Theta_t(\mathcal A)\subset\Theta_t(\mathbb X_H).
\]
This would force both nonempty components of \(\mathcal A\) to lie in the
same neighborhood, a contradiction. Hence \(\mathcal A\) is connected.}

\section{Basic Reproduction Number}\label{sec:r0}

In this section we define the basic reproduction number $\mathcal{R}_0$ of system \eqref{eq:cholera-nonlocal} and investigate its asymptotic behavior with respect to the dispersal rate $d_I$.

\subsection{Definition of \texorpdfstring{$\mathcal{R}_0$}{R0}}

System \eqref{eq:cholera-nonlocal} possesses the unique disease-free equilibrium
\(Q_0:=(0,0)^{\mathsf T}\). Let
\(\mathcal G:=\mathcal B+\mathcal C\), where
\[
\mathcal{B}=
\left(
  \begin{array}{cc}
    \mathcal{T}_1 & 0 \\
    c(x) & -m(x) \\
  \end{array}
\right)
\quad
\text{and}
\quad
\mathcal{C}=
\left(
  \begin{array}{cc}
    \alpha(x) H(x) & \beta(x)H(x) \\
    0 & 0 \\
  \end{array}
\right).
\]
Linearizing system \eqref{eq:cholera-nonlocal} at $Q_0$, we get
\begin{equation}\label{eq:linearization}
\left\{\begin{array}{ll}
\vspace{1mm}\displaystyle
\frac{\partial \bar{I}}{\partial t}=d_I\int_{\Omega}J(x-y)[\bar{I}(y,t)-\bar{I}(x,t)]\mathrm{d}y+\alpha(x) H(x) \bar{I}+\beta(x)H(x) \bar{P}-b(x) \bar{I}, & (x, t) \in \Omega \times(0, \infty), \\
\vspace{1mm}\displaystyle
\frac{\partial \bar{P}}{\partial t}=c(x) \bar{I}-m(x) \bar{P}, & (x, t) \in \Omega \times(0, \infty), \\
\vspace{1mm}\displaystyle
\bar{I}(x, 0)=\bar{I}^{0}(x) \geq 0, \quad \bar{P}(x, 0)=\bar{P}^{0}(x) \geq 0, & x \in \bar{\Omega}.
\end{array}\right.
\end{equation}
\textcolor{black}{Throughout this section, \(s(\cdot)\) and \(r(\cdot)\) denote
the spectral bound and spectral radius of a linear operator or matrix,
respectively.} Since $\mathcal{T}_1$ is resolvent-positive, the operator $\mathcal{B}$ is resolvent-positive and
\[
s(\mathcal{B})=\max\{s(\mathcal{T}_1),-\min_{x\in\bar\Omega}m(x)\}<0.
\]
Moreover, the semigroup $\{T_{\mathcal{B}}(t)\}_{t\geq0}$ generated by $\mathcal{B}$ is positive. Then we can define a linear operator $\mathcal{L}$ on $\mathbb{X}$ by
\[
(\mathcal{L} \varphi)(x)=\int_{0}^{\infty} \mathcal{C}(x)\left[T_{\mathcal{B}}(t) \varphi\right](x) \mathrm{d} t=\mathcal{C}(x) \int_{0}^{\infty}\left[T_{\mathcal{B}}(t) \varphi\right](x) \mathrm{d} t,
\]
where $\varphi\in\mathbb{X}$ represents the initial distribution of infectious humans and \textit{Vibrio cholerae}, and $(\mathcal{L}\varphi)(x)$ describes the spatial distribution of the total new infections generated during the infectious period. The standard procedure (see \cite{Diekmann1990JMB,Liang2019}) allows us to define the basic reproduction number as
\[
\mathcal{R}_0:=r(\mathcal{L}).
\]
\subsection{Asymptotic properties of \texorpdfstring{$\mathcal{R}_0$}{R0}}

We next consider the eigenvalue problem associated with the linearized system \eqref{eq:linearization}:

\begin{equation}\label{eq:eigenproblem}
\left\{\begin{array}{ll}
\vspace{1mm}\displaystyle
d_I\int_{\Omega}J(x-y)[\psi_I(y)-\psi_I(x)]\mathrm{d}y+\alpha(x) H(x) \psi_I+\beta(x)H(x) \psi_P-b(x) \psi_I=\eta \psi_I, & x \in \Omega, \\
\vspace{1mm}\displaystyle
c(x) \psi_I-m(x) \psi_P=\eta \psi_P , & x \in \Omega.
\end{array}\right.
\end{equation}
\begingroup\color{black}
Let
\[
\mathcal G_0(x)=
\left(
  \begin{array}{cc}
   -d_I\int_{\Omega}J(x-y)\mathrm{d}y+\alpha(x) H(x)-b(x) & \beta(x)H(x) \\
    c(x) & -m(x) \\
  \end{array}
\right).
\]
Denote
\[
\begin{aligned}
\kappa_0(x)=s(\mathcal G_0(x))= & -\frac{d_I\int_{\Omega}J(x-y)\mathrm{d}y-\alpha(x) H(x)+b(x)+m(x)}{2} \\
& +\frac{\sqrt{(-d_I\int_{\Omega}J(x-y)\mathrm{d}y+\alpha(x) H(x)-b(x)+m(x))^{2} + 4  c(x) \beta(x)H(x) }}{2}
\end{aligned}
\]
for $x \in \bar{\Omega}$, and write
$\bar{\kappa}_0:=\max_{x\in\bar\Omega}\kappa_0(x)$. We further make the
following assumption:
\begin{itemize}
\item [\textbf{(A3)}] There exists an open set $\Omega_* \subset \Omega$
such that
$(\bar{\kappa}_0-\kappa_0)^{-1}\notin L^1(\Omega_*)$.
\end{itemize}
\endgroup

By \cite[Theorem 3.2]{Liang2019}, we have the following result:

\begin{lemma}\label{lem:principal-eigenvalue} If Assumption \textbf{(A3)}
holds, then $\eta^0 :=s(\mathcal{B}+\mathcal{C})$ is the principal eigenvalue
of \eqref{eq:eigenproblem} with a positive eigenfunction
$\psi^0(x):=(\psi_I^0(x),\psi_P^0(x)) \in \mathbb{X}_+$.
\end{lemma}

\begingroup\color{black}
The eigenfunction $\psi^0$ is in fact strictly positive in both components. We first prove that $\psi_I^0>0$ on $\bar\Omega$. Rewriting the first equation of \eqref{eq:eigenproblem} as
\[
d_I\int_\Omega J(x-y)\psi_I^0(y)\,\mathrm{d}y
=\bigl(\eta^0+a(x)-\alpha(x)H(x)+b(x)\bigr)\psi_I^0(x)-\beta(x)H(x)\psi_P^0(x),
\]
Suppose that $\psi_I^0(x_0)=0$ for some $x_0\in\bar\Omega$. Since $\psi_I^0\ge0$, $\psi_P^0\ge0$ and $J>0$,
\[
0\le d_I\int_\Omega J(x_0-y)\psi_I^0(y)\,\mathrm{d}y=-\beta(x_0)H(x_0)\psi_P^0(x_0)\le0,
\]
so that $\int_\Omega J(x_0-y)\psi_I^0(y)\,\mathrm{d}y=0$, hence $\psi_I^0\equiv0$. The first equation of \eqref{eq:eigenproblem} then yields $\beta(x)H(x)\psi_P^0(x)\equiv0$, so $\psi_P^0\equiv0$, contradicting $\psi^0\not\equiv0$. Thus $\psi_I^0>0$ on $\bar\Omega$.

The second equation of \eqref{eq:eigenproblem} reads
\[
c(x)\psi_I^0(x)=(\eta^0+m(x))\psi_P^0(x),
\]
whose left-hand side is strictly positive because $c(x)>0$ and $\psi_I^0>0$. Together with $\psi_P^0\ge0$ this forces $\eta^0+m(x)>0$ and
\[
\psi_P^0(x)=\frac{c(x)\psi_I^0(x)}{\eta^0+m(x)}>0
\]
on $\bar\Omega$. Hence $\psi^0\gg0$. This is the strict positivity used to construct the Lyapunov functional in Theorem~\ref{thm:extinction} and the subsolution in Theorem~\ref{thm:endemic-stability}.
\endgroup

\begin{lemma}\label{lem:sign-of-eta} The quantity $\mathcal{R}_0-1$ has the same sign as $\eta^0$.
\end{lemma}
\begin{proof} Since $\mathcal{B}$ is resolvent-positive, it follows from \cite[Theorem 3.12]{Thieme2009} that

\[
(\lambda I - \mathcal{B})^{-1}\phi= \int_0^\infty \mathrm{e}^{-\lambda t} T_{\mathcal{B}}(t) \phi \mathrm{d} t, \quad \forall \lambda > s(\mathcal{B}), \phi \in \mathbb{X}.
\]
In view of $s(\mathcal{B})<0$, letting $\lambda=0$ yields

\[
 - \mathcal{B}^{-1}\phi= \int_0^\infty  T_{\mathcal{B}}(t) \phi \mathrm{d} t, \quad \forall \phi \in \mathbb{X}.
\]
Hence $\mathcal{L}=-\mathcal{C}\mathcal{B}^{-1}$. By \eqref{eq:linearization}, the linear operator $\mathcal{B}+\mathcal{C}$ generates a positive $C_0$-semigroup, so it is resolvent-positive by \cite[Theorem 3.12]{Thieme2009}. Combining this with \cite[Theorem 3.5]{Thieme2009}, we conclude that $s(\mathcal{B}+\mathcal{C})$ and $r(-\mathcal{C}\mathcal{B}^{-1})-1$ have the same sign, which proves the lemma.
\end{proof}

We proceed to examine the limiting behavior of $\mathcal{R}_0$ with respect to the dispersal rate $d_I$. To highlight the dependence on $d_I$, we write $\mathcal{B}$ and $\mathcal{R}_0$ as $\mathcal{B}(d_I)$ and $\mathcal{R}_0(d_I)$, respectively, in what follows.

Throughout this subsection, the results of \cite{Zhang2021,Zhang2022,Zhang2024} are applied under their stated positivity and regularity hypotheses, which are satisfied in the present setting by \textbf{(H1)} and by the kernel assumptions of Section \ref{sec:intro}.

\begin{theorem}\label{thm:r0-limits} The following statements about $\mathcal{R}_0(d_I)$ hold: \begin{itemize}
\item [(i)] $\lim_{d_I \to 0^+} \mathcal{R}_0(d_I)= \max_{x \in \bar{\Omega}} \left\{\frac{\alpha(x) H(x)}{b(x)}+\frac{ c(x) \beta(x)H(x)}{b(x)m(x)}\right\}:= \max_{x \in \bar{\Omega}} \mathcal{R}_0^L$.
\item [(ii)] $ \lim_{d_I \to +\infty} \mathcal{R}_0(d_I) =\frac{\int_{\Omega}\left(\alpha(x) H(x) +\frac{ c(x) \beta(x)H(x)}{m(x)}\right) \mathrm{d}x}{\int_{\Omega} b(x)\mathrm{d}x}:=\mathcal{R}_0^A. $
\end{itemize}
\end{theorem}

\begin{proof} To prove (i), for any $l >0$ and $d_I\geq0$, we define

\[
\mathcal{E}(l,d_I)=s\left(\mathcal{B}(d_I)+\frac{1}{l}\mathcal{C}\right).
\]
By \cite[Lemma 2.5(i)]{Zhang2021}, for any given $d_I \ge 0$, there exists a unique $\mathcal{R}_0(d_I)>0$ such that
\[
\mathcal{E}(l,d_I)\left\{\begin{array}{cc}
                                            \vspace{1mm}\displaystyle
                                            <0, & l>\mathcal{R}_0(d_I), \\
                                            \vspace{1mm}\displaystyle
                                            =0, & l=\mathcal{R}_0(d_I), \\
                                            >0, & 0<l<\mathcal{R}_0(d_I).
                                          \end{array}\right.
\]
By \cite[Theorem A.1]{Zhang2024}, $\mathcal{E}(l,d_I)$ is continuous in $(l,d_I)\in(0,\infty)\times[0,\infty)$. Hence, taking the limit gives
\[
\lim_{d_I \to 0^+} \mathcal{E}(l,d_I)=\mathcal{E}(l,0).
\]
An application of \cite[Lemma 2.5]{Zhang2022} then gives
\begin{equation}\label{eq:r0-limit-1}
\lim_{d_I \to 0^+} \mathcal{R}_0(d_I)=\mathcal{R}_0(0).
\end{equation}

Letting $d_I\to0^+$ in this identity yields $\mathcal{E}(\mathcal{R}_0(0),0)=s\left(\mathcal{B}(0)+\frac{1}{\mathcal{R}_0(0)}\mathcal{C}\right)=0$. When $d_I=0$,
\[
 \mathcal{B}(0) + \frac{1}{l} \mathcal{C} = \begin{pmatrix}
-b(x) + \frac{1}{l}\alpha(x)H(x) & \frac{1}{l}\beta(x)H(x) \\
c(x) & -m(x)
\end{pmatrix}=:  \mathcal G^1(x, l).
\]
Since $\mathcal{B}(0)+\frac{1}{l}\mathcal{C}$ is a multiplication operator, its spectral bound is the supremum of the local spectral bounds, that is, $\mathcal{E}(l,0)=\sup_{x\in\bar\Omega}s(\mathcal G^1(x,l))$. As $\mathcal G^1(x,l)$ is cooperative, its spectral bound $s(\mathcal G^1(x,l))$ vanishes if and only if
\[
\det(\mathcal G^1(x, l)) = \left( b(x) - \frac{1}{l}\alpha(x)H(x) \right) m(x) - \frac{1}{l}\beta(x)H(x)c(x) = 0.
\]
Solving for $l$ at each $x$ gives
\[
l = \frac{\alpha(x)H(x)}{b(x)} + \frac{c(x)\beta(x)H(x)}{b(x)m(x)}=\mathcal{R}_0^L(x).
\]
Since $s(\mathcal G^1(x,l))$ is strictly decreasing in $l$ for each $x$, $\mathcal{E}(l,0)=0$ holds if and only if $l=\max_{x\in\bar\Omega}\mathcal{R}_0^L(x)$. Combining this with \eqref{eq:r0-limit-1} completes the proof of (i).

We next prove (ii). Let $d_I=\frac{1}{\chi}$. For any $l>0$ and $\chi>0$, define

\[
\widehat{\mathcal{E}}(l,\chi)=s\left(\mathcal{B}\left(\frac{1}{\chi}\right)+\frac{1}{l}\mathcal{C}\right).
\]
Again by \cite[Lemma 2.5]{Zhang2021}, for any $\chi>0$, there exists $\mathcal{R}_0(\frac{1}{\chi})>0$ such that

\[
\widehat{\mathcal{E}}(l,\chi)\left\{\begin{array}{cc}
                                            \vspace{1mm}\displaystyle
                                            <0, & l>\mathcal{R}_0(\frac{1}{\chi}), \\
                                            \vspace{1mm}\displaystyle
                                            =0, & l=\mathcal{R}_0(\frac{1}{\chi}), \\
                                            >0, & 0<l<\mathcal{R}_0(\frac{1}{\chi}).
                                          \end{array}\right.
\]
By \cite[Theorem 4.4]{Zhang2024}, for any $l>0$, there exists a unique $\tilde{\lambda}(l)\ge-\underline m$ such that $\lim_{\chi\to0^+}\widehat{\mathcal{E}}(l,\chi)=\tilde{\lambda}(l)$.

For any $l>0$ and $\delta>-\underline m$, we define

\[
\tilde{\Gamma}(l,\delta)=\frac{1}{|\Omega|}\int_\Omega \left( \frac{1}{l}\left(\alpha(x)H(x)+ \frac{ c(x) \beta(x)H(x)}{\delta+m(x)} \right) -b(x)\right) \mathrm{d} x.
\]
The function $\tilde{\Gamma}(l,\delta)$ is strictly decreasing in $l>0$ and in $\delta>-\underline m$. Since $\lim_{l\to0^+}\tilde{\Gamma}(l,0)=+\infty$ and $\lim_{l\to+\infty}\tilde{\Gamma}(l,0)<0$, there exists a unique $\mathcal{R}_0^A>0$ satisfying $\tilde{\Gamma}(\mathcal{R}_0^A,0)=0$, given by
\[
\mathcal{R}_0^A = \frac{\int_{\Omega} \left( \alpha(x)H(x) + \frac{c(x)\beta(x)H(x)}{m(x)} \right) \mathrm{d}x}{\int_{\Omega} b(x) \mathrm{d}x}.
\]
By \cite[Theorem 4.4 (i)]{Zhang2024}, $\tilde{\lambda}(l)$ is the unique root of $\tilde{\Gamma}(l,\delta)=\delta$ in $(-\underline m,\infty)$. Evaluating this at $l=\mathcal{R}_0^A$ gives $\tilde{\Gamma}(\mathcal{R}_0^A,\tilde{\lambda}(\mathcal{R}_0^A))=\tilde{\lambda}(\mathcal{R}_0^A)$. Since $\tilde{\Gamma}(\mathcal{R}_0^A,0)=0$, the uniqueness of the root guarantees that
\[
\tilde{\lambda}(\mathcal{R}_0^A) = 0.
\]

We next determine the sign of $\tilde{\lambda}(l)$ around $\mathcal{R}_0^A$ through the following claim.

\textbf{Claim.} The function $\tilde{\lambda}(l)$ satisfies:
\[
\tilde{\lambda}(l) \begin{cases} < 0, & l > \mathcal{R}_0^A, \\ > 0, & 0 < l < \mathcal{R}_0^A. \end{cases}
\]

Indeed, for any $l \in (0, \mathcal{R}_0^A)$, the strict monotonicity of $\tilde{\Gamma}$ with respect to $l$ implies
\[
\tilde{\Gamma}(l, 0) > \tilde{\Gamma}(\mathcal{R}_0^A, 0) = 0.
\]
If $\delta\le0$, the strict monotonic decrease of $\tilde{\Gamma}$ with respect to $\delta$ yields
\[
\tilde{\Gamma}(l, \delta) \ge \tilde{\Gamma}(l, 0) > 0 \ge \delta.
\]
This shows that $\tilde{\Gamma}(l,\delta)=\delta$ has no real root in the interval $(-\underline m,0]$. Consequently, the unique real root must be strictly positive, that is, $\tilde{\lambda}(l)>0$.

Conversely, for any $l>\mathcal{R}_0^A$, the strict monotonicity of $\tilde{\Gamma}$ with respect to $l$ implies
\[
\tilde{\Gamma}(l, 0) < \tilde{\Gamma}(\mathcal{R}_0^A, 0) = 0.
\]
If $\delta\ge0$, the monotonicity of $\tilde{\Gamma}$ with respect to $\delta$ yields
\[
\tilde{\Gamma}(l, \delta) \le \tilde{\Gamma}(l, 0) < 0 \le \delta.
\]
Thus the equation $\tilde{\Gamma}(l,\delta)=\delta$ has no real root in $[0,\infty)$. Hence the unique root must satisfy $\tilde{\lambda}(l)<0$. This completes the proof of the \textbf{Claim}.

Finally, \cite[Lemma 2.5]{Zhang2022} gives
\[
\lim_{d_I \to +\infty} \mathcal{R}_0(d_I) = \lim_{\chi \to 0^+} \mathcal{R}_0\left( \frac{1}{\chi} \right) = \mathcal{R}_0^A.
\]
The proof of statement (ii) is now complete.
\end{proof}

\section{Threshold dynamics}\label{sec:threshold}

This section addresses the long-term behavior of cholera transmission, which is driven by direct and indirect pathways. The threshold parameter $\mathcal{R}_0$ serves as a global index determining whether the epidemic will die out or persist.

\subsection{Disease extinction}

To begin with, we examine the scenario where $\mathcal{R}_0 \le 1$.

\begin{theorem}\label{thm:extinction} Assume that Assumptions \textbf{(A1)} and
\textbf{(A3)} hold.
\begin{itemize}
\item[(a)] If $\mathcal{R}_0<1$, then $Q_0$ is globally asymptotically stable in $\mathbb{X}_H$.
\item[(b)] If $\mathcal{R}_0=1$ and \textcolor{black}{Assumption \textbf{(A2)}}
holds in addition, then $Q_0$ is globally asymptotically stable in
$\mathbb{X}_H$.
\end{itemize}
\end{theorem}
\begin{proof} Both parts rely on the Lyapunov functional below and differ only in the way its monotonicity is converted into convergence. Consider the Lyapunov function $\mathbb{V}$ as follows.
\[
\mathbb{V}:=\int_\Omega \left(\psi_I^0(x)\bar{I}(x,t)+\frac{\beta(x)H(x)}{c(x)}\psi_P^0(x)\bar{P}(x,t)\right)\,\mathrm{d}x,
\]
where $\psi_I^0$, $\psi_P^0\gg 0$ are the eigenfunctions associated with the principal eigenvalue $\eta^0$. Since the integrand is non-negative, $\mathbb{V} \ge 0$, with $\mathbb{V} =0 $ if and only if $\bar{I}=\bar{P} \equiv 0$.

Calculating the time derivative of $\mathbb{V}$ along trajectories, we have
\begin{eqnarray*}
  \frac{\mathrm{d} \mathbb{V}}{\mathrm{d} t} &=& \int_\Omega \psi_I^0(x)\frac{\partial \bar{I}(x,t)}{\partial t}+\frac{\beta(x)H(x)}{c(x)}\psi_P^0(x)\frac{\partial \bar{P}(x,t)}{\partial t}\,dx \\
   &=&  \int_\Omega  \psi_I^0(x)\left[d_I\int_{\Omega}J(x-y)[\bar{I}(y,t)-\bar{I}(x,t)]dy+\alpha(x)(H(x)-\bar{I}) \bar{I}+\beta(x)(H(x)-\bar{I}) \bar{P}-b(x) \bar{I}\right]\,dx \\
   && + \int_\Omega \frac{\beta(x)H(x)}{c(x)}\psi_P^0(x)\left[c(x) \bar{I}-m(x) \bar{P}\right]\,dx.
\end{eqnarray*}
From \eqref{eq:eigenproblem}, Lemma \ref{lem:principal-eigenvalue} and the symmetry of the kernel $J(x-y)=J(y-x)$, we know
\begin{eqnarray*}
  \int_\Omega \psi_I^0(x) d_I \int_{\Omega}J(x-y)\bar{I}(y,t)\,dy\,dx &=& \int_\Omega \bar{I}(y,t) d_I \int_\Omega J(y-x) \psi_I^0(x)\,dx\,dy \\
  &=&  \int_\Omega \bar{I}(x,t) d_I \int_\Omega J(x-y) \psi_I^0(y)\,dy\,dx \\
  &=& \int_\Omega \bar{I}(x,t) \Big[\eta^0 \psi_I^0 +d_I\int_{\Omega}J(x-y) \psi_I^0(x)\, dy \\
  && -\alpha(x) H(x) \psi^0_I- \beta(x)H(x) \psi^0_P+b(x) \psi^0_I \Big]\,dx
\end{eqnarray*}
and
\begin{eqnarray*}
  \int_\Omega \frac{\beta(x)H(x)}{c(x)}\psi_P^0(x)\left[c(x) \bar{I}-m(x) \bar{P}\right]dx
   &=& \int_\Omega \left(\beta(x)H(x) \psi_P^0(x)\bar{I} +\frac{\beta(x)H(x)}{c(x)} \eta^0 \psi_P^0 \bar{P} - \beta(x)H(x) \bar{P} \psi_I^0 \right)dx.
\end{eqnarray*}
Hence, we have
\begin{eqnarray*}
  \frac{\mathrm{d} \mathbb{V}}{\mathrm{d} t} &=& \eta^0 \int_\Omega \left[\bar{I}(x,t) \psi_I^0 + \frac{\beta(x)H(x)}{c(x)} \psi_P^0 \bar{P}\right]dx-\int_\Omega \left[\alpha(x)  \bar{I}^2  + \beta(x) \bar{I} \bar{P}  \right] \psi_I^0 dx \\
   &\leq& \eta^0 \int_\Omega \left[\bar{I}(x,t) \psi_I^0 + \frac{\beta(x)H(x)}{c(x)} \psi_P^0 \bar{P}\right]dx = \eta^0 \mathbb{V}.
\end{eqnarray*}
Since $\eta^0$ and $\mathcal R_0-1$ have the same sign (Lemma \ref{lem:sign-of-eta}), we prove the two parts separately.

\begingroup\color{black}
\emph{Part (a)$:\mathcal{R}_0<1$.} Here $\eta^0<0$, and the identity above gives $\frac{\mathrm d\mathbb V}{\mathrm{d}t}\le\eta^0\mathbb V\le0$, with equality if and only if $\bar I=\bar P\equiv0$.
To pass from the decay of $\mathbb V$ to convergence in the norm of $\mathbb X_H$, we argue by comparison instead of the invariance principle. Since $\psi^0\gg0$ and $\mathbf u_0\in\mathbb X_H$ is bounded, there is $C>0$ with $\mathbf u_0\le C\psi^0$ componentwise. As $\eta^0<0$, the function $C \mathrm{e}^{\eta^0 t}\psi^0$ solves the linearized system \eqref{eq:linearization}. Moreover, since $\bar I,\bar P\ge0$, the nonlinear reaction terms are dominated by the corresponding linear ones,
\[
\alpha(H-\bar I)\bar I\le\alpha H\bar I,\qquad \beta(H-\bar I)\bar P\le\beta H\bar P,
\]
so $\Theta_t\mathbf u_0$ is a subsolution of the cooperative linear system \eqref{eq:linearization}. By Lemma \ref{lem:comparison}(i),
\[
\Theta_t\mathbf u_0\le C \mathrm{e}^{\eta^0 t}\psi^0\qquad(t\ge0),
\]
so that $\Theta_t\mathbf u_0\to Q_0$ uniformly on $\bar\Omega$ as $t\to\infty$. Finally, since $C$ can be chosen proportional to $\|\mathbf u_0\|_{\mathbb X}$, this also gives the stability of $Q_0$, and hence its global asymptotic stability in $\mathbb X_H$, which completes the proof.

\emph{Part (b):$\mathcal{R}_0=1$.} Here $\eta^0=0$, and
\[
  \frac{\mathrm d\mathbb V}{\mathrm{d}t}=-\int_\Omega\bigl(\alpha\bar I^2+\beta\bar I\bar P\bigr)\psi_I^0\,\mathrm{d}x\le0 .
\]
For the stability, fix $\varepsilon>0$ and choose $\delta>0$ with $\delta\|\psi^0\|_{\mathbb X}/\min_{x\in\bar\Omega}\min\{\psi_I^0(x),\psi_P^0(x)\}<\varepsilon$. If $\|\mathbf u_0\|_{\mathbb X}<\delta$ and $C:=\max_{x\in\bar\Omega}\max\{\bar I^0(x)/\psi_I^0(x),\bar P^0(x)/\psi_P^0(x)\}$, then $\mathbf u_0\le C\psi^0$ and $C\|\psi^0\|_{\mathbb X}<\varepsilon$. Since $\eta^0=0$, the function $C\psi^0$ is a stationary solution of the linearized system \eqref{eq:linearization}, and the domination inequalities above make it a supersolution of \eqref{eq:cholera-nonlocal}. By Lemma \ref{lem:comparison}(i), $\Theta_t\mathbf u_0\le C\psi^0$ for all $t\ge0$, whence $\|\Theta_t\mathbf u_0\|_{\mathbb X}<\varepsilon$.

For the attraction, $\mathbb V$ is nonnegative and nonincreasing, hence convergent along every orbit, and $\{\Theta_t\}$ is asymptotically smooth on the bounded positively invariant set $\mathbb X_H$ by Theorem \ref{thm:asymptotic-smoothness}. The LaSalle invariance principle for asymptotically smooth semiflows (see, e.g., \cite[Chapter~3]{Hale1988} and, for the discrete-time form, \cite[Theorem~1.1.1]{Zhao2017}) therefore applies. Let $\mathbf u^*\in\omega(\mathbf u_0)$. Since $\mathbb V$ is constant along the orbit through $\mathbf u^*$, the identity for $\mathrm d\mathbb V/\mathrm{d}t$ gives $\bar I^*\equiv0$. As $\omega(\mathbf u_0)$ is invariant, the orbit through $\mathbf u^*$ stays in $\{\bar I\equiv0\}$, and the $\bar I$-equation then yields $\beta H\bar P^*\equiv0$, hence $\bar P^*\equiv0$. Thus $\omega(\mathbf u_0)=\{Q_0\}$, so $\Theta_t\mathbf u_0\to Q_0$ in $\mathbb X$.

Together with the stability established above, this gives the global asymptotic stability of $Q_0$ in $\mathbb X_H$, which completes the proof.
\endgroup
\end{proof}

\begin{remark}
When $\mathcal R_0<1$, the weighted total infection $\mathbb V(t)$ decreases exponentially, at the rate $-\eta^0>0$. Biologically, although some locations may locally support transmission, the eigenfunction-weighted removal of infected hosts and pathogens, together with dispersal, outweighs the eigenfunction-weighted generation of new infections, so that the infection decays and the disease is eradicated across the whole domain. When $\mathcal R_0=1$, the weighted linear generation and removal balance exactly and $\mathbb V$ is merely nonincreasing. Extinction is then driven by the quadratic terms $-\alpha\bar I^2-\beta\bar I\bar P$, which reflect the depletion of susceptibles as the infection grows, and the LaSalle invariance principle turns this dissipation into convergence to $Q_0$.
\end{remark}

\subsection{Persistence of infection}

Next, we investigate the situation in which $\mathcal{R}_0 > 1$. Before presenting the main results of this section we introduce several lemmas that will be used repeatedly below.

\begin{lemma}\label{lem:strong-positivity} For any $\mathbf{u}_0 \in \mathbb{X}_H$, if there exists $\tilde{t} \geq 0$ such that $\mathbf{u}(\cdot, \tilde{t}, \mathbf{u}_0) \not\equiv 0$, then $\mathbf{u}(\cdot, t, \mathbf{u}_0) \gg 0$ for all $t > \tilde{t}$.
\end{lemma}
\begin{proof} Since $\textbf{u}(\cdot,\tilde{t}, \textbf{u}_0) \not \equiv 0 $ indicates $\bar{I}(\cdot,\tilde{t}, \textbf{u}_0) \not \equiv 0$  or  $\bar{P}(\cdot,\tilde{t}, \textbf{u}_0) \not \equiv 0$, we establish this result by analyzing each scenario one by one.

\textbf{Case 1:} $\bar{I}(\cdot,\tilde{t}, \textbf{u}_0) \not \equiv 0$.

By the first equation of system \eqref{eq:cholera-nonlocal}, we have
\[
\frac{\partial \bar{I}(x,t)}{\partial t} \geq d_I\int_{\Omega}J(x-y)\bar{I}(y,t)\mathrm{d}y-\left[d_I\int_{\Omega}J(x-y)\mathrm{d}y+b(x)\right] \bar{I}(x,t).
\]
Using the proof of \cite[Lemma 3.3]{Lin2025}, we deduce that $\bar{I}(x,t) > 0$ for any $t > \tilde{t}$ and $x \in \bar{\Omega}$. By the $\bar{P}$-equation in \eqref{eq:cholera-nonlocal}, we obtain
\begin{eqnarray}\label{eq:strong-positivity-1}
\bar{P}(x,t) &=& e^{-m(x)(t-\tilde{t})  }\bar{P}(x,\tilde{t})+\int_{\tilde{t}}^t e^{- m(x)(t-s) } c(x) \bar{I}(x,s) d s >0
\end{eqnarray}
for all $t>\tilde{t}$ and $x \in \bar{\Omega}$.

\textbf{Case 2:} $\bar{P}(\cdot,\tilde{t}, \textbf{u}_0) \not \equiv 0$.

\textcolor{black}{From \eqref{eq:strong-positivity-1}, it follows that $\bar{P}(\cdot,t)\not\equiv0$ for all $t\ge\tilde{t}$.} We now claim that for any $\xi > 0$, there exist $\hat{t} \in [\tilde{t},\tilde{t}+\xi)$ and $\hat{x} \in \bar{\Omega}$ such that $\bar{I}(\hat{x},\hat{t})>0$.

Assume, to the contrary, that $\bar{I}(\cdot,t)\equiv0$ for every $t\in[\tilde t,\tilde t+\xi)$. Then $\frac{\partial \bar{I}}{\partial t}(\cdot,t)\equiv0$ on this interval, and the $\bar{I}$-equation of system \eqref{eq:cholera-nonlocal} gives
\[
\beta(x)H(x)\bar{P}(x,t)=0
\]
for all $(x,t)$ in the interval.
Since $\beta,H>0$, this implies
$\bar{P}(\cdot,t)\equiv0$, contradicting \eqref{eq:strong-positivity-1}.
Since $\xi>0$ is arbitrary, for every $t>\tilde{t}$ there exists $s\in(\tilde{t},t)$ with $\bar{I}(\cdot,s)\not\equiv0$. Applying \textbf{Case 1} on the interval $[s,t]$ then yields $\bar{I}(x,t)>0$ and $\bar{P}(x,t)>0$ for all $x\in\bar{\Omega}$ and all $t>\tilde{t}$.
\end{proof}

\begin{lemma}\label{lem:strong-subhomogeneity} For any $t > 0$, the solution map $\Theta_t$ is strongly subhomogeneous in the sense that for any $\mathbf{u}_0 \in \mathbb{X}_H$ with $\mathbf{u}_0 \gg 0$ and $\varsigma \in (0,1)$, there holds
\[
\Theta_t(\varsigma \mathbf{u}_0) \gg \varsigma \Theta_t(\mathbf{u}_0).
\]
\end{lemma}

\begin{proof} Let $\textbf{u}(x,t,\textbf{u}_0)$ be the solution of system \eqref{eq:cholera-nonlocal} with $\textbf{u}(\cdot,0,\textbf{u}_0) = \textbf{u}_0$. Define $\tilde{\textbf{u}}(x, t) = \varsigma \textbf{u}(x,t,\textbf{u}_0)$, $\varsigma \in (0,1)$. Then for any $t>0$, $x \in \Omega$, we have
\begin{eqnarray*}
  \frac{\partial (\varsigma \bar{I})}{\partial t} &=& d_I\int_{\Omega}J(x-y)[\varsigma \bar{I}(y,t)-\varsigma \bar{I}(x,t)]dy+\varsigma \alpha(x)(H(x)-\bar{I}) \bar{I}+\varsigma \beta(x)(H(x)-\bar{I}) \bar{P}-\varsigma b(x) \bar{I} \\
   &\leq& d_I\int_{\Omega}J(x-y)[\varsigma \bar{I}(y,t)-\varsigma \bar{I}(x,t)]dy+ \alpha(x)(H(x)-\varsigma \bar{I}) \varsigma \bar{I}+ \beta(x)(H(x)-\varsigma\bar{I}) \varsigma\bar{P}- b(x) \varsigma \bar{I}
\end{eqnarray*}
and
\begin{eqnarray*}
  \frac{\partial (\varsigma \bar{P})}{\partial t} &=& \varsigma c(x) \bar{I}-\varsigma m(x) \bar{P},
\end{eqnarray*}
which implies that $\tilde{\textbf{u}}(x,t)$ is a subsolution of \eqref{eq:cholera-nonlocal} with $\tilde{\textbf{u}}(x,0) = \varsigma \textbf{u}_0$. Thus, by the comparison principle for subsolutions \textcolor{black}{(Lemma \ref{lem:comparison}(i))}, we obtain $\varsigma \textbf{u}(x,t,\textbf{u}_0) \leq \textbf{u}(\cdot,t, \varsigma \textbf{u}_0)$ for all $t \ge 0$. This shows that $\Theta_t$ is subhomogeneous.

Next, we prove that $\Theta_t : \mathbb{X}_H \to \mathbb{X}_H $ is strongly subhomogeneous. For any $\textbf{u}_0\in \mathbb{X}_H$ with $\textbf{u}_0 \gg 0$ and $\varsigma \in (0,1)$, let
\[
v(x,t)=(v_I(x,t),v_P(x,t))=\textbf{u}(\cdot,t,\varsigma \textbf{u}_0)-\varsigma \textbf{u}(\cdot,t, \textbf{u}_0).
\]
Then \(v(x,0)=0\) and \(v(x,t)\ge0\) for all \(t\ge0\) and
\(x\in\bar\Omega\). To lighten the notation, set
\[
I:=\bar I(x,t,\mathbf u_0),
\qquad
P:=\bar P(x,t,\mathbf u_0),
\]
\[
I_\varsigma:=\bar I(x,t,\varsigma\mathbf u_0),
\qquad
P_\varsigma:=\bar P(x,t,\varsigma\mathbf u_0).
\]
Moreover, we have

\begin{align*}
\frac{\partial I_\varsigma}{\partial t}
&=
d_I\int_\Omega J(x-y)[I_\varsigma(y,t)-I_\varsigma(x,t)]\,\mathrm{d}y
+\alpha(x)(H-I_\varsigma)I_\varsigma
+\beta(x)(H-I_\varsigma)P_\varsigma
-b(x)I_\varsigma,\\
\frac{\partial I}{\partial t}
&=
d_I\int_\Omega J(x-y)[I(y,t)-I(x,t)]\,\mathrm{d}y
+\alpha(x)(H-I)I
+\beta(x)(H-I)P
-b(x)I.
\end{align*}
Subtracting these equations gives
\begin{align*}
\frac{\partial v_I}{\partial t}
&=
d_I\int_\Omega J(x-y)[v_I(y,t)-v_I(x,t)]\,\mathrm{d}y\\
&\quad
+\alpha(x)\bigl[(H-I_\varsigma)I_\varsigma
-\varsigma(H-I)I\bigr]\\
&\quad
+\beta(x)\bigl[(H-I_\varsigma)P_\varsigma
-\varsigma(H-I)P\bigr]-b(x)v_I.
\end{align*}
Substituting \(I_\varsigma=\varsigma I+v_I\) and
\(P_\varsigma=\varsigma P+v_P\), then collecting terms, gives
\begin{align*}
&\alpha(x)\Bigl[
(H-I_\varsigma)I_\varsigma
-\varsigma(H-I)I
\Bigr]\\
&\qquad
=
\alpha(x)\Bigl[
\bigl(H-2\varsigma I\bigr)v_I
-v_I^2
+\varsigma(1-\varsigma)I^2
\Bigr],
\\[2mm]
&\beta(x)\Bigl[
(H-I_\varsigma)P_\varsigma
-\varsigma(H-I)P
\Bigr]\\
&\qquad
=
\beta(x)\Bigl[
\bigl(H-\varsigma I\bigr)v_P
-\varsigma Pv_I
-v_Iv_P
+\varsigma(1-\varsigma)
IP
\Bigr].
\end{align*}
Thus,
\begin{equation}\label{eq:subhomogeneous-1}
\begin{aligned}
\frac{\partial v_I}{\partial t}
&=
d_I\int_\Omega J(x-y)[v_I(y,t)-v_I(x,t)]\,\mathrm{d}y\\
&\quad
+\alpha(x)\bigl[(H-2\varsigma I)v_I-v_I^2
+\varsigma(1-\varsigma)I^2\bigr]\\
&\quad
+\beta(x)\bigl[(H-\varsigma I)v_P-\varsigma Pv_I
-v_Iv_P+\varsigma(1-\varsigma)IP\bigr]
-b(x)v_I\\
&=
d_I\int_\Omega J(x-y)[v_I(y,t)-v_I(x,t)]\,\mathrm{d}y
+\Upsilon(x,t)\\
&\quad
+\bigl[\alpha(x)(H-2\varsigma I)
-\beta(x)\varsigma P-b(x)\bigr]v_I
-\alpha(x)v_I^2-\beta(x)v_Iv_P\\
&\ge
d_I\int_\Omega J(x-y)[v_I(y,t)-v_I(x,t)]\,\mathrm{d}y
+\Upsilon(x,t)-\Lambda_\varsigma v_I,
\end{aligned}
\end{equation}
where
\[
\Upsilon(x,t)
=
\alpha(x)\varsigma(1-\varsigma)I^2
+\beta(x)\varsigma(1-\varsigma)IP
+\beta(x)(H-\varsigma I)v_P
\]
and
\[
\Lambda_\varsigma
:=
\bar b+\bar\alpha\bar H(1+2\varsigma)
+(1+\varsigma)\bar\beta
\frac{\bar c\bar H}{\underline m}.
\]
Let $\{T_V(t)\}_{t\geq0}$ be the solution semigroup on $\mathbb{Y}$ associated with the linear equation:
\[
\begin{aligned}
\frac{\partial V(x,t)}{\partial t}
&=
d_I\int_\Omega J(x-y)[V(y,t)-V(x,t)]\,\mathrm{d}y
-\Lambda_\varsigma V(x,t),\\
&\hspace{8cm} x\in\Omega,\quad t>0.
\end{aligned}
\]
Then the solution to the following equation:
\begin{equation*}
\left\{\begin{array}{ll}
\vspace{1mm}\displaystyle
\frac{\partial \tilde{v}(x,t)}{\partial t}
=
d_I\int_{\Omega}J(x-y)[\tilde{v}(y,t)-\tilde{v}(x,t)]\mathrm{d}y
+\Upsilon(x,t)-\Lambda_\varsigma\tilde{v},
& (x, t) \in \Omega \times(0, \infty), \\
\vspace{1mm}\displaystyle
\tilde{v}(x, 0)= 0, & x \in \Omega,
\end{array}\right.
\end{equation*}
can be written as
\begin{equation}\label{eq:subhomogeneous-2}
  \tilde{v}(x,t)=\int_0^t T_V(t-s) \Upsilon(x,s) \mathrm{d}s, \ x \in \Omega,\  t>0.
\end{equation}
By Lemma \ref{lem:strong-positivity}, we see that $\Upsilon(x,t)>0$ for all $x \in \bar{\Omega}$ and $t>0$. By \eqref{eq:subhomogeneous-2} and the strong positivity of $\{T_V(t)\}_{t\geq0}$, it follows that $\tilde{v}(x,t)>0 $ holds for all $x \in \bar{\Omega}$ and $t>0$. Applying the comparison principle to \eqref{eq:subhomogeneous-1}, we consequently deduce that $v_I(\cdot,t)\gg0$ for any $t>0$. Therefore, $\bar{I}_{\varsigma}(x,t)>\varsigma \bar{I}(x,t, \textbf{u}_0)$ for all $x \in \bar{\Omega}$ and $t>0$.

On the other hand, the function $v_P(x,t)$ satisfies
\[
\frac{\partial v_P(x,t)}{\partial t}=c(x) v_I(x,t)-m(x) v_P(x,t).
\]
Integrating this equation gives
\[
v_P(x,t)= \int_0^t \mathrm{e}^{-m(x)(t-s)}c(x) v_I(x,s)\mathrm{d}s>0,\quad x \in \bar{\Omega},\  t>0.
\]
This inequality implies that $\bar{P}_{\varsigma}(x,t)>\varsigma \bar{P}(x,t, \textbf{u}_0)$ for all $x \in \bar{\Omega}$ and $t>0$. Thereby, the desired result is established.
\end{proof}

We now state and prove the main result for the case $\mathcal{R}_0 > 1$.

\begin{theorem} \label{thm:endemic-stability} Assume that Assumptions
\textbf{(A1)}--\textbf{(A3)} hold. If $\mathcal{R}_0 > 1$, then system
\eqref{eq:cholera-nonlocal} possesses a unique positive steady state
$$Q^*:=\bigl(\bar I^*(x),\bar P^*(x)\bigr) \gg 0,$$
which is globally asymptotically stable in $\mathbb{X}_H \setminus \{0\}$.
\end{theorem}

\begin{proof} Let $\mathcal{H}(x) = \left( H(x), \frac{c(x)H(x)}{m(x)} \right)^{\mathsf T}$. Clearly, $\mathcal{H}$ is a stationary supersolution of system \eqref{eq:cholera-nonlocal}: in the $\bar{I}$-equation the right-hand side reduces to $d_I\int_{\Omega}J(x-y)[H(y)-H(x)]\mathrm{d}y-b(x)H(x)\le0$ by Assumption \textbf{(A1)}, while the $\bar{P}$-equation holds with equality. Hence the solution map satisfies $\Theta_t(\mathcal{H}) \le \mathcal{H}$ for all $t \ge 0$. Since $\mathcal{R}_0 > 1$, Lemma \ref{lem:sign-of-eta} gives $\textcolor{black}{\eta^0}>0$ with an associated positive eigenfunction $\psi^0\gg0$.

%

We first construct a lower bound for the discrete solution map.

Let $M_0:=\max_{x\in\bar\Omega}\bigl(\alpha(x)\psi_I^0(x)+\beta(x)\psi_P^0(x)\bigr)>0$. For $\epsilon>0$ let $a$ solve $a'=a(\eta^0-M_0a)$ with $a(0)=\epsilon$, and set $\mathbf v(t):=a(t)\psi^0$. Since $\mathcal G\psi^0=\eta^0\psi^0$ (Lemma \ref{lem:principal-eigenvalue}) and $\alpha\psi_I^0+\beta\psi_P^0\le M_0$, substitution gives
\[
  \partial_t(a\psi_I^0)=a\eta^0\psi_I^0-M_0a^2\psi_I^0
  \le a\eta^0\psi_I^0-a^2\bigl(\alpha\psi_I^{0\,2}+\beta\psi_I^0\psi_P^0\bigr),
\]
the right-hand side being the first component of \eqref{eq:cholera-nonlocal} evaluated at $\mathbf v$, while the second component satisfies $\partial_t(a\psi_P^0)\le c\,a\psi_I^0-m\,a\psi_P^0$. Hence $\mathbf v$ is a subsolution on $[0,t_1]$, and Lemma \ref{lem:comparison}(i) yields
\[
  \Theta_t(\epsilon\psi^0)\ge a(t)\psi^0,\qquad 0\le t\le t_1 .
\]
If \(0<\epsilon<\eta^0/M_0\), then \(a'(0)>0\) and
\(a'\le a\eta^0\). Hence \(a\) is increasing and
\(a(t)\le\epsilon \mathrm{e}^{\eta^0t}\).
\textcolor{black}{Choose \(\epsilon\) also small enough that
\(\epsilon \mathrm{e}^{\eta^0t_1}\psi_I^0\le H\). From the second equation in
\eqref{eq:eigenproblem},
\[
c(x)\psi_I^0(x)=(\eta^0+m(x))\psi_P^0(x),
\]
so
\[
a(t)\psi_P^0
\le
\epsilon \mathrm{e}^{\eta^0t}\psi_P^0
=
\frac{c(x)\epsilon \mathrm{e}^{\eta^0t}\psi_I^0}
{\eta^0+m(x)}
\le
\frac{c(x)H(x)}{\eta^0+m(x)}
<
\frac{c(x)H(x)}{m(x)}
\]
for \(0\le t\le t_1\). Thus
\[
a(t)\psi^0\le\mathcal H
\qquad(0\le t\le t_1),
\]
so the subsolution lies in \(\mathbb X_H\).} Therefore
\begin{equation}\label{eq:endemic-lower-bound}
  \Theta_{t_1}(\epsilon\psi^0)\ge a(t_1)\psi^0\ge\epsilon\psi^0 .
\end{equation}

By Corollary \ref{cor:comparison-cholera}, $\Theta_{t_1}$ is a monotone operator on $\mathbb{X}_H$. Applying $\Theta_{t_1}$ repeatedly to \eqref{eq:endemic-lower-bound} and exploiting the supersolution property of $\mathcal{H}$, we establish the following monotone sequence:
\begin{equation} \label{eq:endemic-monotone-sequence}
\epsilon\textcolor{black}{\psi^0} \le \Theta_{t_1}(\epsilon\textcolor{black}{\psi^0}) \le \Theta^2_{t_1}(\epsilon\textcolor{black}{\psi^0}) \le \dots \le \Theta^n_{t_1}(\epsilon\textcolor{black}{\psi^0}) \le \Theta^n_{t_1}(\mathcal{H}) \le \dots \le \Theta_{t_1}(\mathcal{H}) \le \mathcal{H}.
\end{equation}

Next, we establish the convergence of these sequences. Since the single orbit $\gamma^+(\epsilon\textcolor{black}{\psi^0}) = \{\Theta_t(\epsilon\textcolor{black}{\psi^0})\}_{t\ge 0}$ is bounded and the semiflow $\{\Theta_t\}_{t \ge 0}$ is asymptotically smooth (Theorem \ref{thm:asymptotic-smoothness}), that is, asymptotically compact, every bounded orbit has a compact $\omega$-limit set. In particular, the monotone sequence $\{\Theta^n_{ t_1}(\epsilon\textcolor{black}{\psi^0})\}_{n \ge 0}$ has a compact $\omega$-limit set. \textcolor{black}{Since the sequence is monotone and its $\omega$-limit set is compact and nonempty, the sequence has a norm-convergent subsequence. The monotonicity of both the sequence and the norm in the ordered Banach space $\mathbb{X}$ then forces the whole sequence to converge in norm to a limit in $\mathbb{X}_H$.} Thus, we can define
\begin{equation*}
Q_* := \lim_{n \to \infty} \Theta^n_{t_1}(\epsilon\textcolor{black}{\psi^0}) \quad \text{and} \quad Q^* := \lim_{n \to \infty} \Theta^n_{t_1}(\mathcal{H}) \text{ uniformly on } \bar{\Omega},
\end{equation*}
with $Q_* \le Q^*$ and $Q_* \ge \epsilon\textcolor{black}{\psi^0} \gg 0$. By the continuity of the solution map $\Theta_{t_1}$, we obtain
\begin{equation*}
\Theta_{t_1}(Q_*) = Q_* \quad \text{and} \quad \Theta_{t_1}(Q^*) = Q^*.
\end{equation*}
Thus both $Q_*$ and $Q^*$ are positive fixed points of $\Theta_{t_1}$ in $\text{int}(\mathbb{X}_+)$. By Lemma \ref{lem:strong-subhomogeneity}, $\Theta_{t_1}$ is monotone and strongly subhomogeneous on $\mathbb{X}_H$, so \cite[Lemma~2.3.1]{Zhao2017} yields $Q^*=\sigma Q_*$ for some $\sigma>0$. Since $Q_*\le Q^*$, we have $\sigma\ge1$. If $\sigma>1$, then $\lambda:=1/\sigma\in(0,1)$ satisfies $\lambda Q^*=Q_*$, and strong subhomogeneity gives
\[
  Q_*=\Theta_{t_1}(\lambda Q^*)\gg\lambda\Theta_{t_1}(Q^*)=\lambda Q^*=Q_*,
\]
a contradiction. Hence $\sigma=1$, that is,
\begin{equation} \label{eq:endemic-unique-fixed-point}
Q_* = Q^* =: Q^* \gg 0.
\end{equation}

Next, we show that $Q^*$ is a steady state for the continuous-time semiflow $\{\Theta_t\}_{t \ge 0}$. For any $t \ge 0$, since $\Theta_t$ commutes with $\Theta_{t_1}$, we have
\begin{equation*}
\Theta_{t_1}(\Theta_t(Q^*)) = \Theta_t(\Theta_{t_1}(Q^*)) = \Theta_t(Q^*).
\end{equation*}
This implies that $\Theta_t(Q^*)$ is also a positive fixed point of $\Theta_{t_1}$ in $\text{int}(\mathbb{X}_+)$ for any $t \ge 0$. By the uniqueness of the positive fixed point of $\Theta_{t_1}$, we obtain
\begin{equation} \label{eq:endemic-continuous-steady-state}
\Theta_t(Q^*) = Q^*, \quad \forall t \ge 0.
\end{equation}

Now, we prove the global attractivity of $Q^*$ for continuous-time solutions. For any $\textbf{u}_0 \in \mathbb{X}_H \setminus \{0\}$, Lemma \ref{lem:strong-positivity} guarantees that there exists $\tau > 0$ such that $\Theta_\tau(\textbf{u}_0) \gg 0$. Hence, we can choose a sufficiently small $\epsilon > 0$ such that
\begin{equation*}
\epsilon\textcolor{black}{\psi^0} \le \Theta_\tau(\textbf{u}_0) \le \mathcal{H}.
\end{equation*}
By the monotonicity of $\Theta_{t_1}$,
\begin{equation*}
\Theta^n_{t_1}(\epsilon \textcolor{black}{\psi^0}) \le \Theta^n_{t_1}(\Theta_\tau(\textbf{u}_0)) \le \Theta^n_{t_1}(\mathcal{H}), \quad \forall n \ge 0.
\end{equation*}
Letting $n\to\infty$ and using \eqref{eq:endemic-unique-fixed-point}, the squeeze theorem gives
\begin{equation} \label{eq:endemic-discrete-limit}
\lim_{n \to \infty} \Theta^n_{t_1}(\Theta_\tau(\textbf{u}_0))=\Theta_{n t_1 + \tau}(\textbf{u}_0) = Q^* \text{ uniformly on } \bar{\Omega}.
\end{equation}

To extend this to continuous-time convergence, let $\omega(\textbf{u}_0)$ be the $\omega$-limit set of $\textbf{u}_0$. Since the semiflow is asymptotically compact and the orbit is bounded, $\omega(\textbf{u}_0)$ is nonempty and compact. For any $w \in \omega(\textbf{u}_0)$, there is a sequence $s_k \to \infty$ such that $\Theta_{s_k}(\textbf{u}_0) \to w$ in $\mathbb{X}_H$. \textcolor{black}{For $k$ large,} we can write $s_k = n_k t_1 + \tau_k + \tau$, where $n_k \in \mathbb{N}$ and $\tau_k \in [0, t_1)$. Since $[0, t_1]$ is compact, passing to a subsequence we may assume $\tau_k \to \tau^* \in [0, t_1]$ as $k \to \infty$. Using the uniform convergence in \eqref{eq:endemic-discrete-limit}, the continuity of the semiflow, and the steady-state property \eqref{eq:endemic-continuous-steady-state}, we obtain
\begin{equation*}
w = \lim_{k\to\infty} \Theta_{n_k t_1 + \tau_k + \tau}(\textbf{u}_0) = \lim_{k\to\infty} \Theta_{\tau_k} \left( \Theta_{n_k t_1 + \tau}(\textbf{u}_0) \right) = \Theta_{\tau^*}(Q^*) = Q^*.
\end{equation*}
Thus $\omega(\textbf{u}_0) = \{Q^*\}$, so that $\lim_{t\to\infty} \Theta_t(\textbf{u}_0) = Q^*$ uniformly on $\bar{\Omega}$.

\begingroup\color{black}
It remains to prove that \(Q^*\) is Lyapunov stable. This order-interval
argument is the stability counterpart of the standard treatment of monotone
and strongly subhomogeneous maps, in which stability is obtained from the
ordering of solutions rather than from attractivity alone
\cite[Lemma~2.2.1 and Section~2.3]{Zhao2017}. Fix \(\varepsilon>0\) and choose
\(\eta\in(0,1)\) such that
\[
\eta\|Q^*\|_{\mathbb X}<\varepsilon.
\]
Since \(Q^*\gg0\), set
\[
\delta
:=
\eta\min_{x\in\bar\Omega}
\min\{Q_I^*(x),Q_P^*(x)\},
\]
which is strictly positive. If
\(\|\mathbf u_0-Q^*\|_{\mathbb X}<\delta\), then
\[
(1-\eta)Q^*\le\mathbf u_0\le(1+\eta)Q^*
\]
componentwise.

By the monotonicity of \(\Theta_t\),
\[
\Theta_t\bigl((1-\eta)Q^*\bigr)
\le
\Theta_t(\mathbf u_0)
\le
\Theta_t\bigl((1+\eta)Q^*\bigr).
\]
The strong subhomogeneity in Lemma~\ref{lem:strong-subhomogeneity},
together with \(\Theta_t(Q^*)=Q^*\), gives
\[
(1-\eta)Q^*\ll\Theta_t\bigl((1-\eta)Q^*\bigr)
\]
and
\[
Q^*
=
\Theta_t(Q^*)
=
\Theta_t\left(
\frac{1}{1+\eta}(1+\eta)Q^*
\right)
\gg
\frac{1}{1+\eta}\Theta_t\bigl((1+\eta)Q^*\bigr).
\]
Multiplying the last inequality by \(1+\eta>0\) yields
\[
\Theta_t\bigl((1+\eta)Q^*\bigr)
\ll
(1+\eta)Q^*.
\]
Consequently,
\[
(1-\eta)Q^*
\le
\Theta_t(\mathbf u_0)
\le
(1+\eta)Q^*
\]
for all \(t\ge0\). Therefore
\[
\|\Theta_t(\mathbf u_0)-Q^*\|_{\mathbb X}
\le
\eta\|Q^*\|_{\mathbb X}
<
\varepsilon.
\]
Hence \(Q^*\) is Lyapunov stable. Being stable and globally attracting in
\(\mathbb X_H\setminus\{0\}\), it is globally asymptotically stable there.
\endgroup
The proof is complete.
\end{proof}

\begin{corollary}\label{cor:uniform-persistence}
\begingroup\color{black}
Under the assumptions of Theorem \ref{thm:endemic-stability}, the solution semiflow $\{\Theta_t\}_{t\ge0}$ is uniformly persistent on the positively invariant set $\mathbb X_H$: there exists $\varepsilon_0>0$ such that
\[
\liminf_{t\to\infty}\min_{x\in\bar\Omega}\bar I(x,t)\ge\varepsilon_0,\qquad
\liminf_{t\to\infty}\min_{x\in\bar\Omega}\bar P(x,t)\ge\varepsilon_0,
\]
uniformly for all $\mathbf u_0\in\mathbb X_H\setminus\{0\}$.
\endgroup
\end{corollary}

\begin{proof}
\begingroup\color{black}
Set $\mathbb X_0:=\{\mathbf u\in\mathbb X_H:\mathbf u\gg0\}$ and $\rho(\mathbf u):=\min_{x\in\bar\Omega}\min\{u_I(x),u_P(x)\}$, so that $\rho(\mathbf u)=0$ if and only if $\mathbf u\in\mathbb X_H\setminus\mathbb X_0$. By Theorem \ref{thm:asymptotic-smoothness} and the boundedness of $\mathbb X_H$, the semiflow admits a compact global attractor $\mathcal A$. By Lemma \ref{lem:strong-positivity}, every $\mathbf u_0\in(\mathbb X_H\setminus\mathbb X_0)\setminus\{Q_0\}$ satisfies $\Theta_t\mathbf u_0\in\mathbb X_0$ for all $t>0$, so the maximal compact invariant subset of $\mathbb X_H\setminus\mathbb X_0$ is $\mathcal A_\partial=\{Q_0\}$. Moreover, $W^s(Q_0)\cap\mathbb X_0=\emptyset$, since every orbit in $\mathbb X_H\setminus\{0\}$ converges to $Q^*$ by Theorem \ref{thm:endemic-stability}. The standard uniform persistence theorem (see, e.g., \cite{Smith2011,Zhao2017}) then gives the claim.
\endgroup
\end{proof}

\begin{remark}
\textcolor{black}{When $\mathcal{R}_0>1$, Theorem \ref{thm:endemic-stability} states that, from every nonzero initial state in the positively invariant set $\mathbb X_H$, the solution converges to the unique positive steady state $Q^*\gg0$.
Biologically, when $\mathcal R_0>1$ the disease does not die out: in the long run the infection settles into a fixed spatial distribution $Q^*=(\bar I^*,\bar P^*)$, in which the amount of infected hosts and pathogen at each location is determined by how favorable that location is for transmission (the coefficients $H,\alpha,\beta,c,m,b$) and by how infected hosts move (the dispersal rate $d_I$ and kernel $J$). Since every nonzero initial state converges to this same $Q^*$, this eventual distribution does not depend on where the outbreak started or on how large it was. Corollary \ref{cor:uniform-persistence} adds that these densities remain uniformly bounded away from zero, so the infection cannot be driven to arbitrarily low levels.}
\end{remark}

%

\section{Numerical simulations}
\label{sec:numerical}

\textcolor{black}{The numerical study has three aims. First, it verifies the
theoretical analysis results under the stated hypotheses. Second, it compares nonlocal
host dispersal with a local reaction-diffusion model under homogeneous Neumann
conditions. Third, it assesses how spatial heterogeneity affects transmission.
Section~\ref{subsec:sim-scheme} specifies the domain, Gaussian kernel,
discretization, initial data, and parameter values. It also constructs the
semidiscrete system and the discrete next-generation problem. The same
subsection verifies the analytical hypotheses and identifies the dispersal-rate
range in which the main theorems apply. Section~\ref{subsec:sim-thresholds}
examines how
\(\mathcal R_0\) changes with dispersal rate and kernel width, compares the
models at the same movement scale. It uses nonlinear simulations to test
threshold behavior, convergence, and spatial profiles.
Section~\ref{subsec:sim-comparison} quantifies spatial heterogeneity with the
coefficient of variation. It also examines the sensitivity of \(\mathcal R_0\)
to \(\alpha_0\), \(\beta_0\), \(c_0\), and the strength of spatial
heterogeneity. }

\subsection{Numerical setting and hypothesis verification}
\label{subsec:sim-scheme}

\begin{figure}[htbp]
\centering
\includegraphics[width=0.52\textwidth]{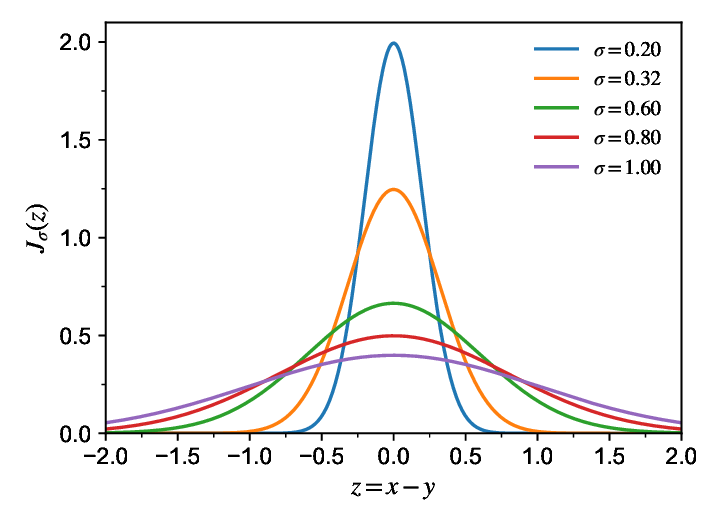}
\caption{The Gaussian kernel $J_\sigma$ in \eqref{eq:sim-kernel} for varying kernel widths.
}
\label{fig:sim-kernel}
\end{figure}

We work on the one-dimensional domain $\Omega=(-2,2)$, which is large enough to display boundary effects, and we use the Gaussian kernel
\begin{equation}
    J_\sigma(z)
    =
    \frac{1}{\sqrt{2\pi}\,\sigma}
    \exp\left(-\frac{z^2}{2\sigma^2}\right),
    \qquad \sigma>0,
    \label{eq:sim-kernel}
\end{equation}
so that the dispersal operator of \eqref{eq:cholera-nonlocal} acts on $\Omega$ only,
\[
    \mathcal{J}_\sigma[u](x)
    =
    \int_{\Omega}J_\sigma(x-y)\bigl[u(y)-u(x)\bigr]\,\mathrm{d}y .
\]
Because $J_\sigma$ is even and $\mathcal{J}_\sigma[1]=0$, dispersal alone preserves the total number of infected hosts. The kernel is normalized on the whole space but integrated over the bounded habitat, so that part of the jump mass leaves the domain. This truncation is more pronounced for wide kernels. The kernel profiles for the values of $\sigma$ are shown in Figure~\ref{fig:sim-kernel}.

For \eqref{eq:cholera-nonlocal}, we fix some parameters in Table~\ref{tab:sim-parameters} by referencing \cite{WangWu2022MCS}, where $\varepsilon\in[0,1)$ measures the amplitude of the spatial heterogeneity and is set to $1/2$ unless stated otherwise. The initial data
\begin{equation}
    I(x,0)
    =
    10^{-3}+2\times10^{-2}
    \exp\left[-\left(\frac{x}{0.20}\right)^2\right],
    \qquad
    P(x,0)=0,
    \label{eq:sim-initial}
\end{equation}
represent a introduction of infected hosts on a small positive background.
\begin{table}[htbp]
\centering
\caption{Model parameter functions and reference values used in the simulations.}
\label{tab:sim-parameters}
\small
\setlength{\tabcolsep}{4pt}
\renewcommand{\arraystretch}{1.0}
\begin{tabular}{lll}
\hline
symbol & meaning & value \\
\hline
$\Omega$ & habitat & $(-2,2)$ \\
$H(x)$ & total human population density & $1$ \\
$\alpha(x)$ & direct transmission rate & $0.7\,(1+\varepsilon\cos\frac{\pi x}{2})$ \\
$\beta(x)$ & indirect transmission rate & $0.5\,(1+\varepsilon\cos\frac{\pi x}{2})$ \\
$c(x)$ & shedding rate of infected hosts & $0.2\,(1+\varepsilon\cos\frac{\pi x}{2})$ \\
$b(x)$ & recovery and disease-induced death rate & $1$ \\
$m(x)$ & decay rate of \textit{Vibrio cholerae} in water & $1$ \\
\hline
\end{tabular}
\end{table}


Now, we discretize the system \eqref{eq:cholera-nonlocal}. We use $N=161$ equally spaced nodes $x_i=-2+(i-1)h$ with $h=4/(N-1)=0.025$ and the composite trapezoidal weights $w_1=w_N=h/2$ and $w_i=h$ for $2\le i\le N-1$. For $\boldsymbol u=(u_1,\ldots,u_N)^{\mathsf T}$, whose $i$-th component represents the value of a function at $x_i$, we approximate the nonlocal operator by
\begin{equation}
    \bigl(\mathsf L_\sigma\boldsymbol u\bigr)_i
    =
    \sum_{j=1}^{N}(\mathsf L_\sigma)_{ij} u_j
    =
    \sum_{j=1}^{N}w_jJ_\sigma(x_i-x_j)(u_j-u_i), \quad i=1, \cdots, N.
    \label{eq:sim-discrete-operator}
\end{equation}
Since $\mathsf L_\sigma\boldsymbol 1=\boldsymbol 0$ and
$\boldsymbol w^{\mathsf T}\mathsf L_\sigma=\boldsymbol 0^{\mathsf T}$,
constant states and the weighted total mass are preserved under dispersal
alone. The corresponding semidiscrete system is
\begin{equation}
\begin{aligned}
    \frac{\mathrm d I_i}{\mathrm{d}t}
    &=
    d_I\sum_{j=1}^{N}w_jJ_\sigma(x_i-x_j)(I_j-I_i)
    +(H_i-I_i)(\alpha_iI_i+\beta_iP_i)-b_iI_i,\\
    \frac{\mathrm d P_i}{\mathrm{d}t}
    &=c_iI_i-m_iP_i,
    \qquad i=1,\ldots,N,
\end{aligned}
\label{eq:sim-semidiscrete}
\end{equation}
where $H_i:=H(x_i)$, $\alpha_i:=\alpha(x_i)$, $\beta_i:=\beta(x_i)$, $c_i:=c(x_i)$, $b_i:=b(x_i)$, $m_i:=m(x_i)$. Here $I_i(t)$ and $P_i(t)$ are the semidiscrete approximations to $\bar I(x_i,t)$ and $\bar P(x_i,t)$, respectively. By \eqref{eq:linearization}, define
\[
    \mathsf F_h=
    \begin{pmatrix}
        \operatorname{\mathrm{d}iag}(H_i\alpha_i)
        & \operatorname{\mathrm{d}iag}(H_i\beta_i)\\
        0_{N\times N} & 0_{N\times N}
    \end{pmatrix},
    \qquad
    \mathsf V_h=
    \begin{pmatrix}
        \operatorname{\mathrm{d}iag}(b_i)-d_I\mathsf L_\sigma & 0_{N\times N}\\
        -\operatorname{\mathrm{d}iag}(c_i) & \operatorname{\mathrm{d}iag}(m_i)
    \end{pmatrix},
\]
\textcolor{black}{where \(\operatorname{\mathrm{d}iag}(s_i)\) denotes the diagonal matrix formed by the nodal values \(s_i\). Thus, the discrete basic reproduction number is}
\[
    \textcolor{black}{\mathcal R_{0,h}
    =
    r\bigl(\mathsf F_h\mathsf V_h^{-1}\bigr).}
\]
This is the discrete counterpart of the two-compartment formulation in Section~\ref{sec:r0}. To simplify the calculation, we eliminate the pathogen component from the eigenvalue problem. \textcolor{black}{This step is an exact algebraic elimination, not an approximation, and the resulting problem gives exactly the same numerical value of \(\mathcal R_{0,h}\) as the two-compartment problem. We use this form only because it is more convenient for computation.} The reduced generalized eigenvalue problem is
\begin{equation}
    Q\boldsymbol v
    =
    \mathcal{R}_{0,h}B\boldsymbol v ,
    \label{eq:sim-geneig}
\end{equation}
where
\[
    \mathsf W=\operatorname{\mathrm{d}iag}(w_1,\ldots,w_N),
    \qquad
    \mathsf S=\mathsf W^{1/2}\mathsf L_\sigma\mathsf W^{-1/2},
\]
and then
\[
    Q=\operatorname{\mathrm{d}iag}\!\left(
        \textcolor{black}{H_i(\alpha_i+\beta_i c_i/m_i)}
    \right),
    \qquad
    B=\operatorname{\mathrm{d}iag}(b_1,\ldots,b_N)-d_I\mathsf S.
\]
The largest generalized eigenvalue of this reduced problem is used below.
The full and reduced calculations are compared in the numerical checks that
follow.

Next, we verify \textcolor{black}{Assumptions \textbf{(H1)} and
\textbf{(A1)}--\textbf{(A3)}} by Table \ref{tab:sim-parameters}. The
coefficients are smooth and strictly positive, and $H\equiv1$ implies
$\mathcal{J}_\sigma[H]=0$, so \textcolor{black}{Assumptions \textbf{(A1)} and
\textbf{(H1)}} hold for every $d_I>0$ and every $\sigma>0$.
For \textcolor{black}{Assumption \textbf{(A2)}} we note that the in-domain kernel
mass is minimal at the endpoints of $\Omega$, where it equals $\tfrac12$ up to
an exponentially small error, so that $\underline a=\tfrac12d_I$. The
Lipschitz constant \eqref{eq:Lphi} of the reaction term on $\mathbb{X}_H$ is
\[
  L_\Phi=\sup_{\mathbb{X}_H}\max\bigl\{|\partial\Phi/\partial I|,
  |\partial\Phi/\partial P|\bigr\}=1.275,
\]
and a direct computation gives
\[
  d_I>\frac{L_\Phi(1+\bar c/\underline m)-\underline b}{1/2}=1.315 .
\]
\textcolor{black}{Assumption \textbf{(A3)}} also holds. For the chosen coefficients
$H=b=m=1$ and the cosine profiles used here, a direct calculation of the
spectral bound $\kappa_\Theta$ from Section~\ref{sec:r0} shows that
$\kappa_\Theta$ has a strict maximum at $x=0$. For $d_I=2.0$, $5.0$ and $7.0$,
the second derivative at the origin is $-4.019\times10^{-1}$,
$-1.030\times10^{-1}$ and $-6.681\times10^{-2}$, respectively. Hence
$\bar\kappa_\Theta=\kappa_\Theta(0)$ and the difference
$\bar\kappa_\Theta-\kappa_\Theta(x)$ is bounded by $Cx^2$ near $x=0$ for some
$C>0$. Its reciprocal is therefore not integrable in any neighbourhood of
the origin, which verifies \textcolor{black}{Assumption \textbf{(A3)}}. The boundary cutoff at
$\sigma=0.20$ is below $1.6\times10^{-23}$ and does not affect this check.

\begin{figure}[!htbp]
\centering
\includegraphics[width=0.64\textwidth]{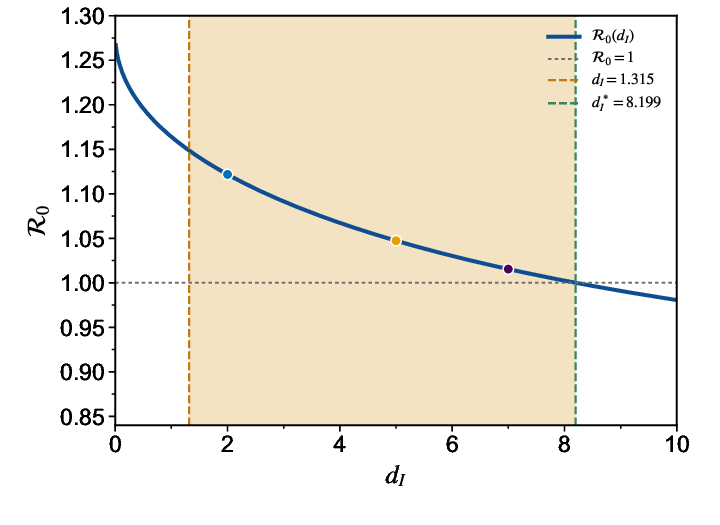}
\caption{Parameter region used to verify the hypotheses for $\sigma=0.20$.
The curve is $\mathcal{R}_0(d_I)$, and the shaded band
$1.315<d_I<8.199$ is the intersection of the region where
\textcolor{black}{Assumption \textbf{(A2)}} holds and the region where the disease
is endemic. The vertical lines mark the boundary $d_I=1.315$ for
\textcolor{black}{Assumption \textbf{(A2)}} and the threshold $d_I^*=8.199$, while the markers
identify the three rates used in the time-dependent simulations. }
\label{fig:sim-hypotheses}
\end{figure}

Now let's give an example of the corresponding kernel width. For $\sigma=0.20$
the diffusion threshold rate is $d_I^*=8.199$, so $\mathcal{R}_0(d_I)>1$ when
$d_I \in (1.315,8.199)$: there the hypotheses of Theorems
\ref{thm:asymptotic-smoothness} and \ref{thm:endemic-stability} hold while the
disease is endemic. This is visualized in Figure~\ref{fig:sim-hypotheses}. In
fact, we should note that if the selected kernel width is too wide, it will
result in the absence of a diffusion rate range that can guarantee Assumption
\textbf{(A2)} and $\mathcal{R}_0(d_I)>1$, which will render the results of
global dynamics invalid.

\subsection{Basic reproduction number and threshold dynamics}
\label{subsec:sim-thresholds}

For $\varepsilon=1/2$,
$$
\mathcal{R}_0^L(x)=\frac{\alpha(x) H(x)}{b(x)}+\frac{ c(x) \beta(x)H(x)}{b(x)m(x)}=0.8+0.45\,\cos\left( \frac{\pi x}{2}\right)+0.025\,\cos^2\left( \frac{\pi x}{2}\right)
$$
and
$$
\mathcal{R}_0^A=\frac{1}{4}\int_{-2}^{2}0.8+0.45\,\cos\left( \frac{\pi x}{2}\right)+0.025\,\cos^2\left( \frac{\pi x}{2}\right) dx=0.8125.
$$
Clearly, $\max_{x\in\bar{\Omega}}\mathcal{R}_0^L=\mathcal{R}_0^L(0)=1.275$. By Theorem~\ref{thm:r0-limits}, the limit of $\mathcal R_0$ as $d_I\to0$ is $1.275$, while its limit as $d_I\to\infty$ is $0.8125$. The first value is the local basic reproduction number at the most favourable location $x=0$. The second is the spatial average over the whole habitat. Thus the two limits lie on opposite sides of one. When host movement is very limited, infection can persist near the favourable location. When mixing is strong, infection is spread into less favourable regions and the overall basic reproduction number falls below one. Increasing mobility therefore moves this system from persistence to extinction, with the critical value $d_I^*$ determined by $\mathcal R_0(d_I^*)=1$. The degenerate model of \cite{WangWu2022MCS} shows the same pattern: its limiting values $1.0578$ and $0.9641$ also lie on opposite sides of one, although the contrast between them is smaller.

\begin{figure}[!t]
\centering
\includegraphics[width=0.62\textwidth]{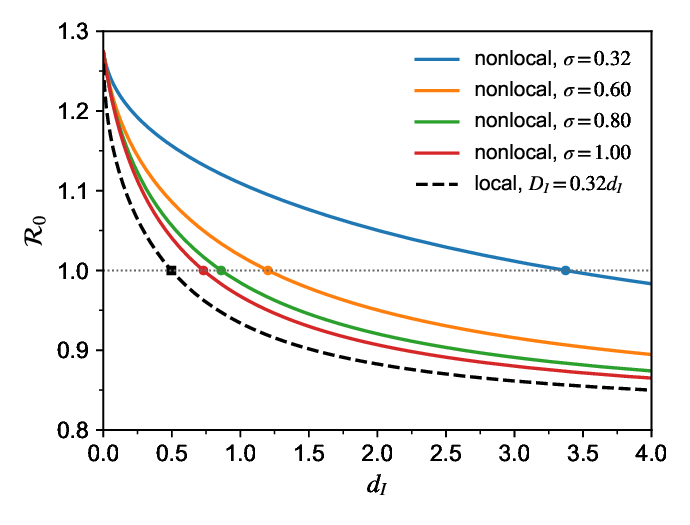}
\caption{Basic reproduction number as a function of the dispersal rate
$d_I$. Solid curves: nonlocal dispersal with the four kernel widths of
Table~\ref{tab:sim-thresholds}, $\sigma=0.32$, $0.60$, $0.80$ and $1.00$
(the value $0.80$ is the reference width used below). Dashed curve: the local
 model with
$D_I=0.32\,d_I$. The dotted horizontal line is $\mathcal{R}_0=1$ and the
markers indicate the computed threshold rates.}
\label{fig:sim-r0}
\end{figure}

Figure~\ref{fig:sim-r0} shows $\mathcal{R}_0$ as a function of $d_I$ for the four kernel widths of Table~\ref{tab:sim-thresholds} and for the local model. All curves decrease monotonically and cross $\mathcal{R}_0=1$ exactly once, and the basic reproduction number of the nonlocal model exceeds that of the local model at every rate, so local diffusion underestimates the risk of disease transmission compared to nonlocal diffusion (the same bias was reported for a nonlocal vector-borne model in \cite{HanBaiLou2025}). The threshold rates, listed in Table~\ref{tab:sim-thresholds}, decrease by more than a factor of three as $\sigma$ grows from $0.32$ to $1.00$, and the spread is not purely dynamical: because the Gaussian kernel is integrated over $\Omega$, only the mass $\int_\Omega J_\sigma$ contributes to the within-habitat jump intensity, which is close to one for narrow kernels but equals $0.9545$ for $\sigma=1.00$. At $d_I=1.5$ this spread even changes the qualitative prediction, since the model with $\sigma=0.32$ still predicts persistence ($\mathcal{R}_0=1.076$), whereas the model with $\sigma=0.80$ and the local model predict extinction.

\begin{table}[htbp]
\centering
\caption{Threshold dispersal rates $d_I^*$ defined by
$\mathcal{R}_0(d_I^*)=1$ for the nonlocal model with different kernel
widths and for the local model with $D_I=0.32\,d_I$.
\textcolor{black}{The local-column entry is \(d_I^*\). Its corresponding
critical diffusion coefficient is \(D_I^*=0.32d_I^*=0.1589\).}
\textcolor{black}{The lower two rows evaluate \(\mathcal R_0\) at
\(d_I=0.2482\) and \(d_I=1.7201\), respectively.}}
\label{tab:sim-thresholds}
\begin{tabular}{lccccc}
\hline
model            & $\sigma=0.32$ & $\sigma=0.60$ & $\sigma=0.80$
                 & $\sigma=1.00$ & local \\
\hline
$d_I^*$          & $3.374$ & $1.202$ & $0.8601$ & $0.7305$ & $0.4965$ \\
\textcolor{black}{$\mathcal{R}_0(0.2482)$} & $1.192$ & $1.144$ & $1.123$ & $1.113$ & $1.065$ \\
\textcolor{black}{$\mathcal{R}_0(1.7201)$} & $1.064$ & $0.965$ & $0.933$ & $0.918$ & $0.892$ \\
\hline
\end{tabular}
\end{table}

To verify the threshold dynamics predicted by the theory, we integrate the nonlinear semidiscrete system \eqref{eq:sim-semidiscrete}, rather than its linearization, from the initial data \eqref{eq:sim-initial} at the three rates inside $d_I \in (1.315,8.199)$. The integration uses SciPy's adaptive Backward Differentiation Formula (BDF) solver with relative and absolute tolerances \(10^{-8}\) and \(10^{-11}\), respectively, and horizon \(T=1600\). As a numerical reliability check, refining the spatial grid from \(N=161\)
to \(N=321\) changes the threshold rate by \(0.0015\%\) at
$\sigma=0.20$, by \(0.0038\%\) at $\sigma=0.80$, and by \(0.012\%\) for the
local model. The value of \(\mathcal R_0\) at \(d_I=1.2\) and
$\sigma=0.20$ changes by less than \(10^{-8}\). The terminal residual of
the discrete vector field stays below \(5\times10^{-13}\), and the computed
solutions remain reflection symmetric to round-off.

\begin{figure}[!htbp]
\centering
\includegraphics[width=0.95\textwidth]{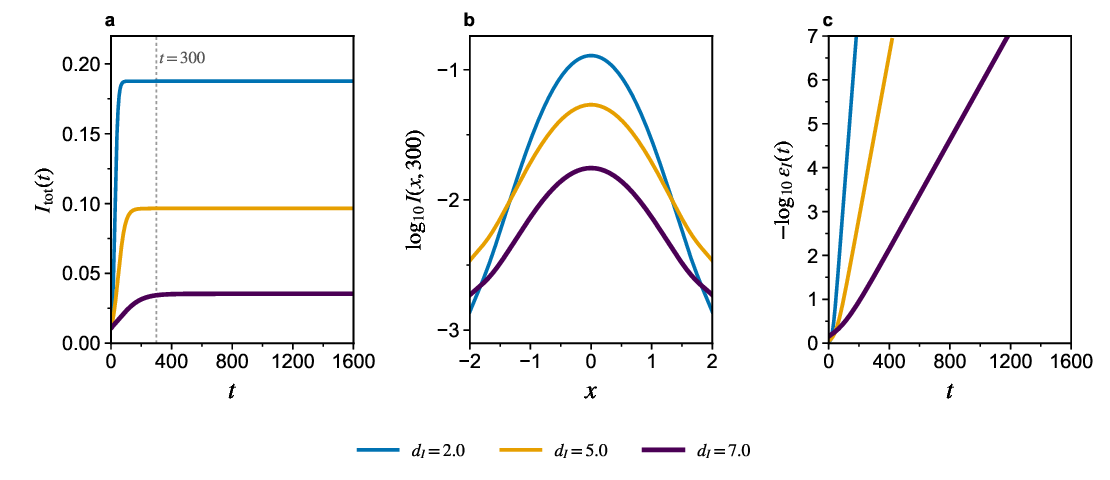}
\caption{Threshold dynamics at $d_I=2.0$, $5.0$ and $7.0$ for
$\sigma=0.20$.
(a) Weighted total infection $I_{\mathrm{tot}}(t)=\sum_iw_iI_i(t)$ over $0\le t\le1600$.
(b) Spatial profile of $\log_{10}I(x,300)$ at $-2\le x\le2$.
(c) \textcolor{black}{Relative gap} $\varepsilon_I(t)=|I_{\mathrm{tot}}(t)-I_{\mathrm{tot}}(1600)|/I_{\mathrm{tot}}(1600)$ plotted as $-\log_{10}\varepsilon_I(t)$ on a linear vertical scale with unit intervals for $0\le t<1600$. \textcolor{black}{Larger values of \(-\log_{10}\varepsilon_I(t)\) mean closer to the finite-time terminal value. Values above \(7\), corresponding to \(\varepsilon_I<10^{-7}\), are not shown.}
}
\label{fig:sim-threshold-dynamics}
\end{figure}

Figure~\ref{fig:sim-threshold-dynamics} reports the weighted total infection
$I_{\mathrm{tot}}(t)=\sum_iw_iI_i(t)$, \textcolor{black}{the spatial profile
$\log_{10}I(x,300)$ of infected hosts at $t=300$}, and the scaled relative
gap \(-\log_{10}\varepsilon_I(t)\), where
\[
\varepsilon_I(t)=
\frac{|I_{\mathrm{tot}}(t)-I_{\mathrm{tot}}(1600)|}{I_{\mathrm{tot}}(1600)},
\]
\textcolor{black}{measured from the finite-time value \(I_{\mathrm{tot}}(1600)\), which is used as a proxy for \(Q^*\).} Figure \ref{fig:sim-threshold-dynamics} (a) verifies \textcolor{black}{the persistence of the solutions and their convergence to the corresponding positive steady states \(Q^*(d_I)\)} predicted by Theorem \ref{thm:endemic-stability}. The different terminal levels also show that larger mobility lowers the total endemic infection. Figure \ref{fig:sim-threshold-dynamics} (b) examines the corresponding spatial distribution at $t=300$, while the profile for $d_I=2.0$ is concentrated near $x=0$ and that for $d_I=7.0$ is lower and decays more slowly away from the centre. This indicates that greater mobility will lower the central peak and spread the infection throughout the habitat. For Figure \ref{fig:sim-threshold-dynamics} (c), \textcolor{black}{smaller values of \(\varepsilon_I\) mean that the solution is closer to the finite-time terminal value used as a proxy for \(Q^*(d_I)\)}. \textcolor{black}{All three curves rise, showing that all three solutions approach their respective steady states}, \textcolor{black}{but the curve for \(d_I=7.0\) rises most slowly, which means that its relative gap \(\varepsilon_I(t)\) decays most slowly.} \textcolor{black}{Taken together, the three panels provide numerical support for the positivity and global attractivity of the respective steady states \(Q^*(d_I)\)}, and they show separately how mobility controls the endemic level, the spatial pattern and the time required to reach the steady state.

\begingroup\color{black}
To compare the two models directly, let $d^*_{\mathrm{NL}}:=d^*_{\mathrm{NL}}(\sigma_0)$ and $d^*_{\mathrm L}$ denote the critical dispersal rates of the nonlocal model at the reference width $\sigma_0=0.80$ and of the local model, respectively. Each is defined by the condition $\mathcal{R}_0(d_I^*)=1$. We then select one rate below both critical values and one rate above both of them,
\begin{equation}
    d_-=\frac12\min\{d^*_{\mathrm{NL}},d^*_{\mathrm L}\}=0.2482,
    \qquad
    d_+=2\max\{d^*_{\mathrm{NL}},d^*_{\mathrm L}\}=1.7201 .
    \label{eq:sim-rates}
\end{equation}
Thus the nonlocal model with $\sigma_0=0.80$ and the local model are both in the endemic regime at $d_-$ and in the extinction regime at $d_+$. The other kernel widths in Table~\ref{tab:sim-thresholds} are shown only to illustrate the dependence of the threshold on $\sigma$. They need not share the same regime at $d_+$. For example, at $\sigma=0.32$ one has $\mathcal{R}_0(d_+)=1.064>1$.
\endgroup

\begin{figure}[!t]
\centering
\includegraphics[width=0.95\textwidth]{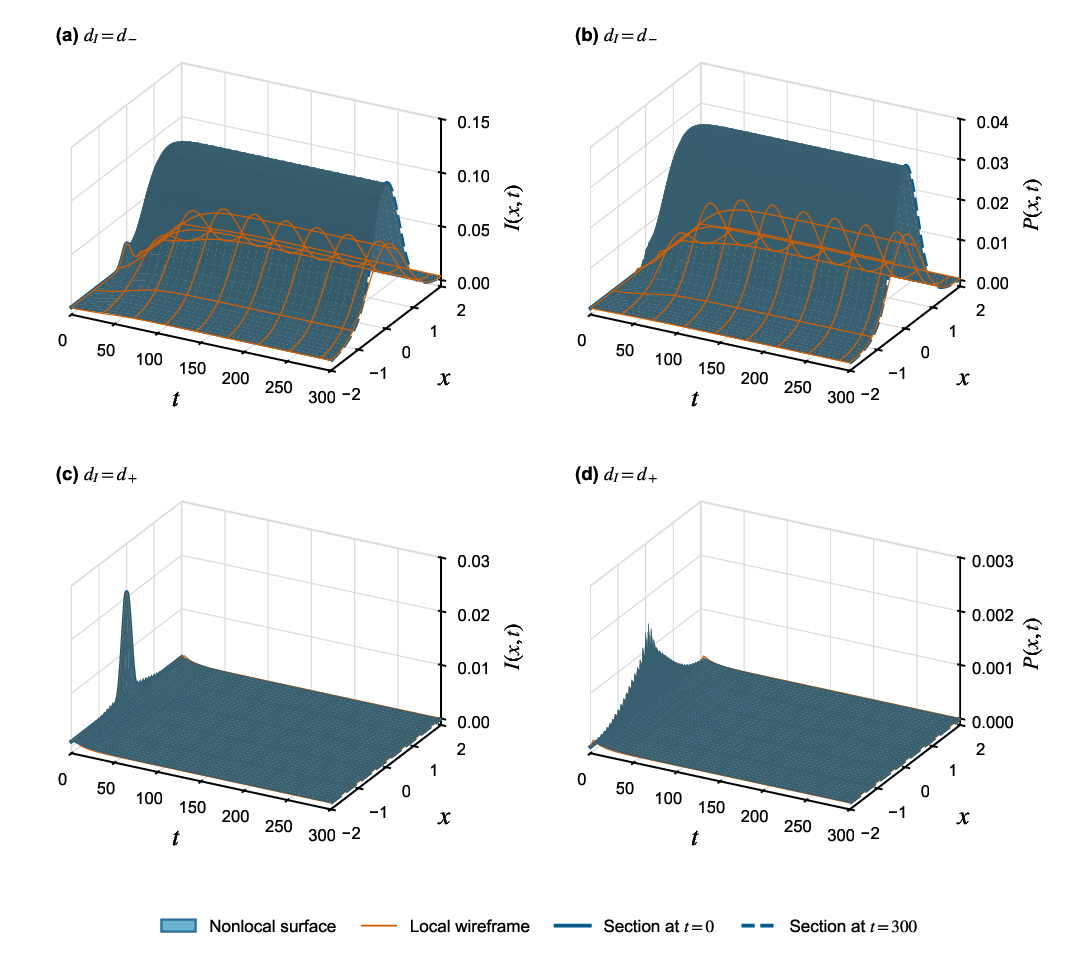}
\caption{Space-time evolution of infected hosts (left) and pathogens (right)
over $0\le t\le300$. \textcolor{black}{Panels (a) and (b) correspond to
\(d_I=d_-\) and show infected hosts and pathogens, respectively. Panels (c)
and (d) correspond to \(d_I=d_+\) and show the same two quantities.}
Top: $d_I=d_-$, for which both models approach positive
endemic distributions. Bottom: $d_I=d_+$, for which both models converge to the
disease-free state. The nonlocal model with $\sigma_0=0.80$ is shown
as a shaded surface and the local model with $D_I=0.32\,d_I$ as a wireframe.
The dark solid and dashed curves mark the sections at $t=0$ and $t=300$,
respectively. Both rows use the same initial data \eqref{eq:sim-initial}.
The vertical scales differ between panels.}
\label{fig:sim-profiles}
\end{figure}

Both simulations start from the same initial data \eqref{eq:sim-initial}, and Figure~\ref{fig:sim-profiles} displays the resulting space-time profiles. In each panel, the left column shows infected hosts $I(x,t)$, the right column shows pathogens $P(x,t)$, the shaded surface is the nonlocal model and the wireframe is the local model. The solid and dashed sections are taken at $t=0$ and $t=300$, respectively. The top row corresponds to $d_I=d_-$ and the bottom row to $d_I=d_+$. For $d_I=d_-$ (Figures~\ref{fig:sim-profiles} (a) and (b)), both models have $\mathcal R_0>1$ (approximately $1.123$ and $1.065$, respectively), so both infected-host profiles grow from the initial data \eqref{eq:sim-initial} and approach the corresponding positive steady states. However, the final infection scale predicted by the two models is different. Near $t=300$, the nonlocal profile has a sharper and higher central peak, with $\max_x I\approx1.29\times10^{-1}$, whereas the local profile is flatter, with $\max_x I\approx7.22\times10^{-2}$. Thus, although both models predict persistence at $d_I=d_-$, the local model substantially underestimates the infection scale. The same difference appears in the pathogen density, because $P$ is driven by $I$. For $d_I=d_+$ (Figures~\ref{fig:sim-profiles} (c) and (d)), both models have $\mathcal R_0<1$ (approximately $0.933$ and $0.892$, respectively), so both the infected-host and pathogen profiles decay toward the disease-free state. \textcolor{black}{During the approach to the disease-free state, the spatial distributions of infected hosts and pathogens differ.}


\subsection{\textcolor{black}{Spatial heterogeneity and parameter sensitivity}}
\label{subsec:sim-comparison}

\begin{figure}[htbp]
\centering
\includegraphics[width=0.95\textwidth]{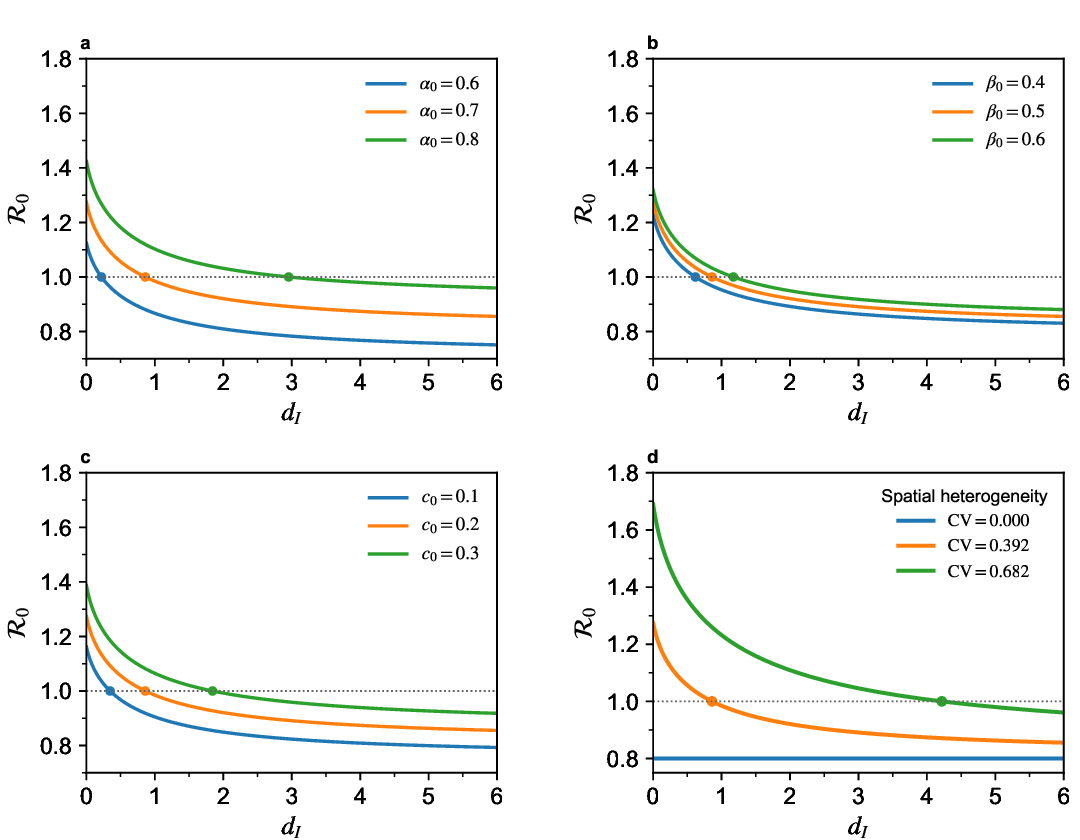}
\caption{Sensitivity of the basic reproduction number to the amplitudes of the spatial profiles and to spatial heterogeneity, with $H=m=b=1$ and \(\sigma_0=0.80\). Panels~(a)--(c) use \(\varepsilon=0.5\).
(a) $\alpha_0=0.6,0.7,0.8$.
(b) $\beta_0=0.40,0.50,0.60$.
(c) $c_0=0.10,0.20,0.30$.
The dotted horizontal line is \(\mathcal R_0=1\). The markers indicate the
threshold rates where the corresponding curves cross it. Panel~(d) fixes
\(\alpha_0=0.7\), \(\beta_0=0.5\) and \(c_0=0.2\), and shows
\(\mathcal R_0(d_I)\) for spatial CV of \(\mathcal R_0^L(x)\) equal to
\(0,0.392,0.682\), corresponding to \(\varepsilon=0,0.5,0.9\). The CV=0
curve remains at \(\mathcal R_0=0.8\) and has no threshold marker.}
\label{fig:sim-sensitivity}
\end{figure}

Inspired by \cite{HanBaiLou2025}, we quantify spatial heterogeneity by the
coefficient of variation (CV) of the local basic reproduction number,
\[
    \operatorname{CV}(\mathcal R_0^L)
    =
    \frac1{\bar{\mathcal R_0^L}}
    \left(
        \frac1{|\Omega|}\int_\Omega
        \bigl(\mathcal R_0^L(x)-\bar{\mathcal R_0^L}\bigr)^2\,\mathrm{d}x
    \right)^{1/2},
\]
where $\bar{\mathcal R_0^L}=|\Omega|^{-1}\int_\Omega \mathcal R_0^L(x)\,\mathrm{d}x$.
This dimensionless ratio measures relative spatial heterogeneity: it is zero
for a spatially constant profile, and larger values mean stronger
heterogeneity. Dividing by the mean removes the effect of the overall scale,
so profiles with different average levels can be compared.
\textcolor{black}{In panels (a)--(c), we fix \(\varepsilon=0.5\) and vary the
amplitudes \(\alpha_0\), \(\beta_0\) and \(c_0\)}
of the spatial profiles:
\[
    \alpha(x)=\alpha_0\left(1+\varepsilon\cos\frac{\pi x}{2}\right),
    \quad
    \beta(x)=\beta_0\left(1+\varepsilon\cos\frac{\pi x}{2}\right),
    \quad
    c(x)=c_0\left(1+\varepsilon\cos\frac{\pi x}{2}\right),
\]
With these choices, the local basic reproduction number becomes
\[
\mathcal R_0^L(x)
=
\alpha(x)+\beta(x)c(x).
\]
Substituting this profile into the definition of CV gives
\[
    \operatorname{CV}(\mathcal R_0^L)
    =
    \frac{
        \sqrt{2}\,\varepsilon
        \sqrt{\left(\alpha_0+2\beta_0c_0\right)^2
        +\left(\frac{\varepsilon\beta_0c_0}{2}\right)^2}
    }{
        2\left(\alpha_0+\beta_0c_0\right)
        +\varepsilon^2\beta_0c_0
    }.
\]
This is the form used to compute the CV values in Figure~\ref{fig:sim-sensitivity} (d).

Now we evaluate the impact of spatial heterogeneity and transmission and shedding parameters on the dynamics of disease transmission.
Figure~\ref{fig:sim-sensitivity}~(a)--(c) show $\mathcal R_0$ as a function of $d_I$ for $\alpha_0=0.6,0.7,0.8$, $\beta_0=0.40,0.50,0.60$ and
$c_0=0.10,0.20,0.30$. Each curve in Figure~\ref{fig:sim-sensitivity} (a)--(c) is obtained by evaluating the spectral radius of the discrete next-generation operator at a grid of dispersal rates \(d_I\). The markers are obtained by solving $\mathcal R_{0,h}(d_I)=1$ with Brent's method. The baseline values are
\[
(\alpha_0,\beta_0,c_0,H,m,b,\varepsilon,\sigma_0)
=
(0.7,0.5,0.2,1,1,1,0.5,0.80),
\]
and only the indicated amplitude is changed in Figure~\ref{fig:sim-sensitivity} (a)--(c). In Figure~\ref{fig:sim-sensitivity}~(a)--(c), $\mathcal R_0$ decreases with $d_I$ and crosses $1$ once. Increasing $\alpha_0$ shifts $d_I^*$ from $0.219$ to $2.955$. Increasing $\beta_0$ shifts it from $0.618$ to $1.172$. Increasing $c_0$ shifts it from $0.346$ to $1.842$. Thus $\alpha_0$ has the strongest effect within these ranges. Figure~\ref{fig:sim-sensitivity}~(d) isolates the effect of heterogeneity itself. It fixes $\alpha_0=0.7$, $\beta_0=0.5$, $c_0=0.2$ and $\sigma_0=0.80$, and varies $\varepsilon=0,0.5,0.9$, which corresponds to $\operatorname{CV}=0,0.392,0.682$. At fixed $d_I$, a larger CV produces a larger $\mathcal R_0$. \textcolor{black}{For \(\varepsilon=0\), the local basic reproduction number is spatially constant, \(\mathcal R_0^L(x)=0.8\). The CV=0 curve is therefore horizontal at \(\mathcal R_0=0.8\).} \textcolor{black}{The CV=0.392 and CV=0.682 profiles cross \(1\) at approximately \(0.860\) and \(4.217\), respectively.} Thus heterogeneity can change a spatially homogeneous case with \(\mathcal R_0=0.8<1\) into a case with \(\mathcal R_0>1\) at sufficiently small \(d_I\), and stronger heterogeneity requires a larger dispersal
rate to suppress the infection. \textcolor{black}{For the \(\varepsilon=0.9\)
case, the spatial mean of \(\mathcal R_0^L\) is \(0.841\) and its maximum is
\(1.691\). The average value is \(0.841<1\), while the central hotspot has
\(1.691>1\), which is why the CV=0.682 curve remains above
\(\mathcal R_0=1\) until \(d_I\approx4.217\).}

\section{Concluding remarks}\label{sec:conclusion}

In this paper we have analyzed a spatially heterogeneous cholera model in which the movement of infected hosts is described by a convolution operator while the waterborne pathogen is assumed to be immobile, so that a degenerate ordinary differential equation is coupled with a nonlocal integro-differential equation. The model is a natural nonlocal counterpart of the partially degenerate cholera model of \cite{WangWu2022MCS}, and it is motivated by the observation that human hosts move over distances that are not negligible compared with the size of the habitat. We have established the following results for system \eqref{eq:cholera-nonlocal}:

\begingroup\color{black}
\emph{(i) The well-posedness and long-time behavior.} We showed that the system generates a global solution semiflow on the positively invariant set $\mathbb X_H$. 
The nonlocal integral term does not, by itself, make the full solution semiflow compact, and the standard theory of dissipative dynamical systems therefore cannot be applied directly. We overcame this difficulty by estimating how the nonlocal term affects the Kuratowski measures of noncompactness of the two components and by combining these estimates with Assumption \textbf{(A2)}.
Under Assumptions \textbf{(A1)} and \textbf{(A2)}, the measures of noncompactness of the infected-host and pathogen components satisfy a closed system of linear differential inequalities whose coefficient matrix is Hurwitz. Consequently, the measure of the image of a bounded set decays exponentially.
This yields the asymptotic smoothness of the semiflow and hence the existence of a connected compact global attractor. 

\emph{(ii) Threshold dynamics.} Using next-generation
operator theory we defined the basic reproduction number $\mathcal{R}_0$ and
proved that it is a sharp threshold parameter. Under Assumptions \textbf{(A1)}
and \textbf{(A3)}, the disease-free equilibrium is globally asymptotically stable
when $\mathcal{R}_0<1$. At the critical value $\mathcal{R}_0=1$, the same
conclusion holds under Assumption \textbf{(A2)}. Under Assumptions
\textbf{(A1)}--\textbf{(A3)}, if $\mathcal{R}_0>1$, the system admits a unique
positive steady state $Q^*$ that is globally asymptotically stable in
$\mathbb X_H\setminus\{0\}$. Two features of this analysis are worth
emphasizing. First, because the pathogen equation is degenerate, the
next-generation operator reduces to the spectral radius of an operator acting
on the infected-host density alone. After discretization, numerical evaluation
reduces to a generalized eigenvalue problem whose reduced matrix is symmetric
in the trapezoidally weighted inner product. In all tested cases, the computed
values of $\mathcal{R}_0(d_I)$ decrease monotonically with $d_I$. Second, the
global attraction and Lyapunov stability of $Q^*$ are obtained from the
monotonicity and strong subhomogeneity of the solution map directly in the
continuous function space $\mathbb{X}_H$. Monotonicity yields the order
comparisons and global attraction, while strong subhomogeneity supplies the
order-interval bounds needed for Lyapunov stability. This avoids the usual step
of extending the semiflow to a Lebesgue space and makes the argument
independent of the measure-theoretic setting in which the nonlocal system is
usually embedded.

\emph{(iii) The asymptotic behavior of $\mathcal{R}_0$ with respect to the dispersal rate and its epidemiological consequences.} As the
dispersal rate tends to zero, $\mathcal{R}_0$ converges to the maximum over the
habitat of the local basic reproduction number. The fate of the epidemic is
therefore governed by the most favorable location for transmission, namely the
hotspot with the largest local basic reproduction number. As the dispersal rate
tends to infinity, $\mathcal{R}_0$ converges to the $b$-weighted spatial
average of the local basic reproduction number. This average coincides with the
plain spatial average when $b$ is constant and corresponds to the complete
mixing of infection over the habitat. These limits suggest how mobility affects
control. In the low-mobility regime, reducing transmission near locations with
the largest local basic reproduction number is expected to have the greatest
effect on global risk. In the high-mobility regime, by contrast, control is
expected to require coordination over the whole region. The numerical
experiments of Section~\ref{sec:numerical} quantify these statements for
Gaussian kernels. For the representative width $\sigma=0.20$, they identify the
interval $1.315<d_I<8.199$ in which Assumption \textbf{(A2)} holds and the disease is
endemic. The experiments do not provide a universal sensitivity ranking. Within
the ranges tested, $\alpha_0$ has the strongest effect among the three profile
amplitudes. The kernel width also has a substantial effect, since the threshold
rate changes by more than a factor of three as $\sigma$ grows from $0.32$ to
$1.00$. Increasing the coefficient of variation raises $\mathcal{R}_0$ at
fixed $d_I$ and can change a homogeneous case with $\mathcal{R}_0=0.8<1$ into
a persistent case at sufficiently small dispersal rates. In the displayed
comparison at $d_I=d_-$, local diffusion underestimates both $\mathcal{R}_0$ and the central infected-host level.

Several assumptions of this work indicate directions for further study. Assumption \textbf{(A1)} yields the invariance of $\mathbb X_H$ and supplies the supersolution used in the construction of $Q^*$. Assumption \textbf{(A2)} yields the decay of the noncompactness measures and the asymptotic smoothness of the semiflow. Assumption \textbf{(A3)} provides the positive principal
eigenfunction and the nondegeneracy required in the threshold analysis. The
extinction result for $\mathcal{R}_0<1$ uses Assumptions \textbf{(A1)} and
\textbf{(A3)}, while the critical case $\mathcal{R}_0=1$ additionally uses
Assumption \textbf{(A2)}. The endemic result and the global asymptotic
stability of $Q^*$ use Assumptions \textbf{(A1)}--\textbf{(A3)}. Whether either
Assumption \textbf{(A2)} or Assumption \textbf{(A3)} can be weakened, or
replaced by a condition on the kernel alone,
is left open. The kernel itself is assumed to be positive and Lipschitz in
Section~\ref{sec:intro}. It would also be of interest to know whether the
conclusions persist when the kernel is allowed to vanish on a set of positive
measure or when Assumption \textbf{(A1)} is replaced by a weaker one. The
pathogen equation is taken to be degenerate, which is a reasonable
first approximation for a well-mixed water reservoir, but bacteria are also
transported by hydrological networks. Incorporating both advection and
dispersal for the pathogen is therefore a natural extension. A further
direction is to distinguish the hyperinfective and hypoinfective states of
\textit{Vibrio cholerae}, which are known to affect the short-term dynamics of an
outbreak, and to replace constant rates by seasonal or climatic time-dependent
functions. Finally, since the parameters of the present model are chosen to
illustrate the theory rather than to fit data, calibrating the model against
surveillance records of a specific epidemic remains an open problem. It would
also be useful to employ the asymptotic profiles of $\mathcal{R}_0$ to
formulate and optimize spatially explicit control strategies. We leave these problems for future investigation.
\endgroup

\section*{Acknowledgments}
This work was supported by the National Natural Science Foundation of China (nos. 12471460, 12526426, 12671594), the Natural Science Foundation of Heilongjiang Province, PR China (no. YQ2024A011).

\appendix
\section{Proof of the set-integral estimate}
\label{app:nu-integral}

\renewcommand{\thesection}{\Alph{section}}

\begin{lemma}\label{lem:nu-set-integral}
Let \(\mathbb Y\) be a Banach space, let \(B\) be a bounded set of
parameters and let \(\{f_\varphi\}_{\varphi\in B}\) be a family of maps
\(f_\varphi:[0,T]\to\mathbb Y\). Put
\[
F(s):=\{f_\varphi(s):\ \varphi\in B\},
\qquad 0\le s\le T.
\]
Assume that
\begin{itemize}
\item[(i)] \(\bigcup_{s\in[0,T]}F(s)\) is bounded;
\item[(ii)] there is \(L'<+\infty\) such that
\[
\|f_\varphi(s)-f_\varphi(s')\|_{\mathbb Y}
\le
L'|s-s'|
\]
for all \(\varphi\in B\) and \(s,s'\in[0,T]\);
\item[(iii)] \(s\mapsto\nu(F(s))\) is Riemann integrable on \([0,T]\).
\end{itemize}
Then
\begin{equation}\label{eq:nu-set-integral}
\nu\left(
\left\{
\int_0^{\mathsf T} f_\varphi(s)\,\mathrm{d}s:\ \varphi\in B
\right\}
\right)
\le
\int_0^{\mathsf T}\nu(F(s))\,\mathrm{d}s.
\end{equation}
\end{lemma}

\begin{proof}
Fix a partition \(0=s_0<s_1<\cdots<s_m=T\) of mesh at most \(\delta\) and
put
\[
S_\varphi
=
\sum_{i=0}^{m-1}(s_{i+1}-s_i)f_\varphi(s_i).
\]
By (ii),
\[
\left\|
\int_0^{\mathsf T} f_\varphi(s)\,\mathrm{d}s-S_\varphi
\right\|_{\mathbb Y}
\le
TL'\delta,
\]
and
\[
S_\varphi
\in
\sum_{i=0}^{m-1}(s_{i+1}-s_i)F(s_i).
\]
Hence the set on the left-hand side of
\eqref{eq:nu-set-integral} is contained in
\[
\sum_{i=0}^{m-1}(s_{i+1}-s_i)F(s_i)
+
\overline{B}_{\mathbb Y}(0,TL'\delta).
\]
Enlarging every member of a finite cover by the closed ball
\(\overline{B}_{\mathbb Y}(0,r)\) increases its diameter by at most \(2r\).
Thus
\[
\nu(A+\overline{B}_{\mathbb Y}(0,r))
\le
\nu(A)+2r.
\]
Using monotonicity, subadditivity and positive homogeneity of \(\nu\), we
obtain
\[
\nu\left(
\left\{
\int_0^{\mathsf T} f_\varphi(s)\,\mathrm{d}s:\ \varphi\in B
\right\}
\right)
\le
\sum_{i=0}^{m-1}(s_{i+1}-s_i)\nu(F(s_i))
+
2TL'\delta.
\]
The first term on the right is a Riemann sum for
\(s\mapsto\nu(F(s))\). Letting the mesh size \(\delta\to0\), condition (iii)
gives \eqref{eq:nu-set-integral}.
\end{proof}



\end{document}